\documentclass[11pt]{article}   
\usepackage[utf8]{inputenc}
\usepackage[a4paper, total={6in, 8in}]{geometry}
\usepackage{graphicx} 
\usepackage{bm}
\usepackage{amsfonts,amssymb}
\usepackage{hyperref}
\usepackage[round]{natbib}
\usepackage{amsmath}
\usepackage{amsthm}
\usepackage{bbm}
\usepackage{algorithm}
\usepackage{setspace}
\usepackage{tabularx}
\usepackage{siunitx}
\usepackage{booktabs} 
\usepackage{multirow}
\usepackage{adjustbox}
\usepackage{makecell}
\usepackage{threeparttable}
\usepackage{appendix}
\usepackage{float}
\usepackage{pdfpages}
 \usepackage{subcaption}
\usepackage{algpseudocode}

\title{Zero-affected Multivariate Tweedie Models with Common-shock Dependence}
\makeatletter
\newenvironment{breakablealgorithm}
  {%
   \begin{center}
   \refstepcounter{algorithm}%
   \hrule height .8pt depth 0pt \kern 2pt
   \renewcommand{\caption}[2][\relax]{%
     {\raggedright\textbf{\fname@algorithm~\thealgorithm} ##2\par}%
     \ifx\relax##1\relax
       \addcontentsline{loa}{algorithm}{\protect\numberline{\thealgorithm}##2}%
     \else
       \addcontentsline{loa}{algorithm}{\protect\numberline{\thealgorithm}##1}%
     \fi
     \kern 2pt\hrule\kern 2pt
   }%
  }
  {%
   \kern 2pt\hrule\relax
   \end{center}
  }
\makeatother

\author{Yiyang Luo, 
Xueyuan Wu\thanks{Corresponding author. Email: xueyuanw@unimelb.edu.au.}\vspace{0.3in}\\ 
	\footnotesize Department of Economics, Faculty of Business and Economics\\
	\footnotesize The University of Melbourne, VIC, AUS
	}
\date{}

\begin{document}
\maketitle

\noindent
\begin{abstract}

This paper develops a unified zero-affected multivariate Tweedie (ZAMTw) framework that accommodates ordinary, zero-inflated, zero-deflated and Type I zero-truncated distributions under a common-shock dependence structure for the compound Poisson--Gamma regime $p\in(1,2)$. The framework separates the latent multivariate Tweedie process from the observation-level zero mechanism through a common nonzero-core representation. A unified two-stage estimation procedure is proposed, in which the first stage estimates the latent Tweedie parameters and common-shock dependence using conditional generalised method of moments (GMM), while the second stage identifies the observation-level zero mechanism by comparing the observed and intrinsic nonzero probabilities. Simulation results demonstrate accurate latent parameter recovery and effective zero-regime identification under both positive and no-common-shock scenarios. An empirical application to a Chinese health-insurance claims portfolio further illustrates the proposed methodology. Compared with ordinary Tweedie regression, the proposed model achieves a better likelihood-based fit and improves out-of-sample marginal zero-probability predictions while maintaining competitive claim amount predictions. The truncation-adjusted estimation further enables model-based reconstruction of latent claim means underlying the observed claims sample. Dimensional projection produces bivariate zero-retained datasets with substantially different zero frequencies and effective nonzero sample sizes, for which independent estimation yields well-calibrated nonzero probabilities and predominantly identifies zero-deflated mechanisms, consistent with the theoretical projection relationship. These findings demonstrate the practical applicability of the proposed framework across different observation regimes and data conditions, and highlight its actuarial relevance for understanding underlying insurance risk profiles.


\end{abstract}



\section{Introduction}

Joint modelling of aggregate insurance claims has become a central theme in actuarial science, reflecting a broader move toward integrated risk assessment across multiple lines of business. In this context, \citet{Tweedie1984} and \citet{Jorgensen1997} provide a natural modelling framework due to its compound Poisson--gamma representation when the power parameter satisfies $1<p<2$. This regime accommodates nonnegative, right-skewed outcomes with a positive probability mass at zero and has been applied to insurance claims modelling \citep{JorgensenDeSouza1994}.

While univariate Tweedie models are well established, their direct extension to multivariate settings presents substantive challenges. In particular, standard univariate formulations cannot capture dependence across multiple claim types, limiting their usefulness for portfolio-level inference. \citet{Furman2010} addressed this limitation by introducing a multivariate Tweedie model based on a common-shock construction, which preserves Tweedie marginal closure while inducing dependence through a shared latent component. This framework has since been applied in actuarial contexts such as loss reserving \citep{Avanzi2016}, offering a principled approach to modelling correlated aggregate losses.

At the same time, many insurance datasets exhibit zero mechanisms that cannot be adequately handled by conventional multivariate Tweedie specifications. Zeros may arise from the intrinsic compound Poisson mechanism, from structural mechanisms that place an observation in an all-zero state across the modelled components \citep{Lambert1992}, or from observation schemes that remove records with no claims across all components. Conversely, zero-retained samples may contain more or fewer all-zero observations than would be expected under the ordinary Tweedie sampling mechanism. Recent actuarial research has also examined zero-inflated Tweedie models for insurance loss prediction \citep{SoValdez2025}. These features highlight the importance of distinguishing the observation-level zero mechanism from the underlying latent claim-generating process.

Earlier research on modified count-data models examined alternative specifications for zero outcomes \citep{Mullahy1986}. Related developments
in multivariate count modelling have addressed zero modification and truncation through explicit distributional mechanisms. \citet{Tian2018} introduced the Type I zero-truncated multivariate Poisson model by conditioning on at least one positive count, thereby retaining dependence while excluding all-zero outcomes. \citet{Zhang2020} further developed a Type I multivariate zero-truncated hurdle model, allowing zero and positive count outcomes to be treated separately. More generally, multivariate zero-inflated and zero-modified count models offer flexible approaches to accommodating excess or deficient zero frequencies \citep{Tian2018}. However, these approaches are primarily designed for discrete count data and do not directly address Tweedie-type aggregate claim amounts, which combine a point mass at zero with a continuous positive distribution. Moreover, accommodating different zero mechanisms within a multivariate Tweedie setting raises an additional inferential challenge: recovering the underlying latent distribution and dependence structure without requiring the observation-level zero regime to be specified in advance.

Motivated by these gaps, this paper develops a unified zero-affected multivariate Tweedie (ZAMTw) model under a common-shock dependence structure. The proposed construction separates the latent multivariate Tweedie process from the observation-level zero mechanism through a common nonzero-core representation. It accommodates Type~I zero-truncated sampling, in which all-zero vectors are excluded, and zero-retained sampling, in which ordinary, zero-inflated and zero-deflated regimes are characterised by the relationship between the observed and intrinsic nonzero probabilities. These regimes are thus incorporated within a common distributional framework, allowing the effects of the observation-level zero mechanism to be distinguished from those of the underlying latent process.

To facilitate inference, we develop a unified two-stage estimation procedure built around the common nonzero core of the observed data. In the first stage, observations with non-all-zero response vectors are used to jointly estimate the latent Tweedie parameters and common-shock dependence structure through conditional generalised method of moments (GMM), building on the moment-based estimation framework of \citet{Hansen1982} and the conditional moment restriction approach of \citet{Newey1993}. The estimation combines conditional first and second moments, cross-moments and zero-pattern probabilities, with regression covariates serving as instruments. In the second stage, the observation-level zero mechanism is identified using the observed and intrinsic nonzero probabilities. For Type~I zero-truncated data, the observed nonzero probability is fixed at one, and no further zero-regime classification is required. For zero-retained data, the observed nonzero probabilities are estimated through Bernoulli regression and compared with those implied by the fitted latent Tweedie process to identify whether the data exhibit an ordinary, zero-inflated or zero-deflated specification. By estimating the common nonzero core before determining the specific zero mechanism, the proposed procedure provides a unified estimation strategy without requiring the zero-retained regime to be specified in advance.

The proposed estimation procedure is evaluated through simulation studies under both positive and no-common-shock scenarios, demonstrating accurate latent parameter recovery and effective zero-regime identification across different observation mechanisms. The framework is further illustrated using a health-insurance claims portfolio containing three claim categories: disease, accident and other. The original trivariate data exhibit a Type I zero-truncated observation structure, and the empirical analysis favours a parsimonious no-common-shock specification. Compared with ordinary Tweedie regression fitted directly to the observed claims, the proposed model achieves a better likelihood-based fit and more accurate out-of-sample marginal zero-probability predictions, while maintaining broadly comparable claim amount predictive performance. Importantly, the truncation-adjusted estimation enables the reconstruction of latent untruncated claim means, distinguishing the underlying claim-generating process from the observed conditional distribution. Furthermore, a dimensional projection analysis of three bivariate datasets with different zero frequencies and effective nonzero sample sizes predominantly identifies the theoretically implied zero-deflated regimes. These findings highlight the applicability of the proposed framework to distributional modelling, predictive assessment, zero-regime identification and the recovery of latent insurance risk characteristics.

The remainder of the paper is organised as follows. Section~\ref{sec:framework} introduces the ZAMTw framework and its special cases. Section~\ref{sec:inference} develops the unified two-stage estimation procedure based on conditional GMM and observation-level zero-regime identification. Section~\ref{sec:simulation} presents the simulation study under positive and no-common-shock scenarios. Section~\ref{sec:application} provides the empirical application to health-insurance claims, including model estimation and comparison, latent mean reconstruction, predictive assessment and dimensional projection analysis. Section~\ref{sec:discussion} discusses the main findings, actuarial implications and directions for future research.

\section{A Unified Zero-affected Multivariate Tweedie Framework}
\label{sec:framework}
\subsection{Review of Multivariate Tweedie Distributions}

\paragraph{Multivariate Tweedie distributions.}

The multivariate Tweedie model extends the univariate framework to jointly represent multiple correlated claim types. Following the common-shock construction of \citet{Furman2010}, dependence is introduced through a shared latent component while preserving Tweedie marginal distributions.

Let
\[
Y_j\sim\operatorname{Tw}(\mu_j,\phi_j,p),\qquad j=0,1,\ldots,m,
\]
be mutually independent Tweedie random variables with a common power parameter \(1<p<2\), corresponding to the compound Poisson--Gamma regime. Here, $Y_0$ represents the shared latent component, while $Y_j$, $j=1,\ldots,m$, represents the idiosyncratic component associated with margin $j$.

The latent multivariate Tweedie vector
$\mathbf W=(W_1,\ldots,W_m)^\top$ is constructed as
\begin{equation}
W_j=a_jY_0+Y_j,
\qquad j=1,\ldots,m,
\label{def: mult-Tweedie}
\end{equation}
where $a_j=\theta_0/\theta_j$ is the canonical common-shock loading and $\theta_j$ denotes the canonical parameter of $Y_j$.

The loading $a_j$ measures the contribution of the shared component to margin $j$, thereby inducing dependence among the components of $\mathbf W$.

Throughout the paper, $\mu_j=E(Y_j)$ and $\phi_j$ denote the mean and dispersion parameters of the $j$-th idiosyncratic component, whereas $\mu_0=E(Y_0)$ and $\phi_0$ refer to the common-shock component.

To distinguish the latent marginal means from those of the idiosyncratic components, define
\begin{equation}\label{eq:latent_marginal_mean}
\nu_j
:=
E(W_j)
=
\mu_j+a_j\mu_0,
\qquad j=1,\ldots,m.
\end{equation}
Accordingly, $\boldsymbol\nu=E(\mathbf W) =(\nu_1,\ldots,\nu_m)^\top$.

\paragraph{Canonical parameterisation and marginal closure.}
For $1<p<2$, the Tweedie canonical parameter is $\theta(\mu)=\frac{\mu^{1-p}}{1-p}$. 
Consequently, the common-shock loading in \eqref{def: mult-Tweedie} becomes
\[
a_j=\frac{\theta_0}{\theta_j}
=\left(\frac{\mu_0}{\mu_j}\right)^{1-p},
\qquad j=1,\ldots,m.
\]

The loading $a_j$ is margin-specific and remains fixed for each margin. Under compatible dispersion parameters, the common-shock construction preserves the Tweedie form of each latent margin,
\[
W_j\sim\operatorname{Tw}(\nu_j,\phi_{W_j},p),
\]
where $\nu_j$ is defined in \eqref{eq:latent_marginal_mean}.

\paragraph{First and second moments.}

The additive common-shock construction provides explicit expressions for the first two moments of the latent multivariate Tweedie vector.

By \eqref{def: mult-Tweedie}, the latent marginal means satisfy \eqref{eq:latent_marginal_mean}.
Using the independence of the Tweedie components and the variance function
$\operatorname{Var}(Y_j)=\phi_j\mu_j^p$, we obtain \begin{equation}\label{eq:latent_marginal_variance}
\operatorname{Var}(W_j)
=
a_j^2\phi_0\mu_0^p
+
\phi_j\mu_j^p.
\end{equation}
For distinct margins $j\neq k$, dependence arises solely through the shared component $Y_0$.
Hence,
\begin{equation}\label{eq:latent_common_shock_covariance}
\operatorname{Cov}(W_j,W_k)
=
a_ja_k\operatorname{Var}(Y_0)
=
a_ja_k\phi_0\mu_0^p
=
\frac{\theta_0}{\theta_j}
\frac{\theta_0}{\theta_k}
\phi_0 \mu_0^p.
\end{equation}

Since the common-shock loadings are positive, the resulting cross-covariances are nonnegative. When the shared component is absent, the cross-covariances vanish and the latent margins are independent.

For subsequent identification of the common-shock parameters, define
\begin{equation}\label{eq:common_shock_S0_Mc_definition}
S_0=\mu_0^{2-p},
\qquad
M_c=\phi_0\mu_0^{2-p}.
\end{equation}
According to the relationship in \eqref{eq:latent_marginal_mean}, substituting the canonical loading into the latent mean identity gives \begin{equation}\label{eq:common_shock_mean_identity}
(\nu_j-\mu_j)\mu_j^{1-p}
=
S_0.
\end{equation}
Similarly, the cross-covariance identity yields
\begin{equation}\label{eq:common_shock_covariance_identity}
\operatorname{Cov}(W_j,W_k)
\mu_j^{1-p}\mu_k^{1-p}
=
M_c,
\qquad j\neq k.
\end{equation}
These identities show that the common-shock mean and covariance contributions can be expressed through two shared quantities, $S_0$ and $M_c$. They provide the theoretical basis for the moment-based dependence estimation developed in Section~\ref{sec:inference}.

\subsection{Common Nonzero Core and ZAMTw Construction}

We now extend the latent common-shock Tweedie model by introducing a common nonzero core and a zero-affected observation mechanism. The common nonzero core represents the distribution of the latent Tweedie vector conditional on at least one component being nonzero. The observation mechanism then determines the probability assigned to the all-zero vector, while preserving this conditional nonzero distribution.

\subsubsection{The Common Nonzero Tweedie Core}
\label{subsubsec:nonzero core}
For $1<p<2$, each Tweedie component admits a compound Poisson--Gamma representation. Let $\lambda_j$ denote the associated Poisson intensity of $Y_j$, given by
\begin{equation}\label{eq:lambda_components}
\lambda_j
=
\frac{\mu_j^{2-p}}
{\phi_j(2-p)},
\qquad
j=0,1,\ldots,m.
\end{equation}

Under the common-shock construction, the latent vector $\mathbf W$ equals $\mathbf 0$ if and only if all its underlying Tweedie components are zero. By independence, the intrinsic all-zero probability is
\begin{equation}\label{eq:pi0_W}
\pi_0^{(\mathbf W)}
=
\Pr(\mathbf W=\mathbf 0)
=
\Pr(Y_0=0)\prod_{j=1}^m\Pr(Y_j=0)
=
\exp\left\{
-\left(
\lambda_0+\sum_{j=1}^m\lambda_j
\right)
\right\}.
\end{equation}

The corresponding intrinsic nonzero probability is
\begin{equation}\label{eq:s_W}
s_{\mathbf W}
:=
\Pr(\mathbf W\neq\mathbf 0)
=
1-\pi_0^{(\mathbf W)}.
\end{equation}
This probability represents the likelihood that the latent multivariate Tweedie process generates at least one nonzero component. It is determined by the underlying compound Poisson intensities and serves as the baseline nonzero probability against which the zero-affected observation mechanisms are characterised.

We define the common nonzero Tweedie core by
\begin{equation}\label{eq:W_plus}
\mathbf W^+
:=
\mathbf W\mid\mathbf W\neq\mathbf 0.
\end{equation}
For $\mathbf z\neq\mathbf 0$, its conditional density is
\begin{equation}\label{eq:density_W_plus}
f_{\mathbf W^+}(\mathbf z)
=
\frac{f_{\mathbf W}(\mathbf z)}
{s_{\mathbf W}}
=
\frac{f_{\mathbf W}(\mathbf z)}
{1-\pi_0^{(\mathbf W)}}.
\end{equation}

\paragraph{Moments of the nonzero core.}

The moments of $\mathbf W^+$ are directly related to those of the latent 
Tweedie vector $\mathbf W$. For any integrable function $g$ satisfying
$g(\mathbf 0)=0$, we have
\begin{equation}\label{eq:nonzero_core_moment_identity}
E\{g(\mathbf W)\}
=
s_{\mathbf W}E\{g(\mathbf W^+)\}.
\end{equation}

Let $\boldsymbol\nu=E(\mathbf W)$ and 
$\boldsymbol\Sigma_{\mathbf W}=\operatorname{Cov}(\mathbf W)$.
Applying \eqref{eq:nonzero_core_moment_identity} to the first and second moments gives
\begin{equation}\label{eq:nonzero_core_mean}
E(\mathbf W^+)
=
\frac{\boldsymbol\nu}{s_{\mathbf W}},
\end{equation}
and
\begin{equation}\label{eq:nonzero_core_second_moment}
E(\mathbf W^+\mathbf W^{+\top})
=
\frac{
\boldsymbol\Sigma_{\mathbf W}
+
\boldsymbol\nu\boldsymbol\nu^\top
}{
s_{\mathbf W}
}.
\end{equation}
Thus,
\begin{equation}\label{eq:nonzero_core_covariance}
\operatorname{Cov}(\mathbf W^+)
=
\frac{\boldsymbol\Sigma_{\mathbf W}}
{s_{\mathbf W}}
-
\frac{\pi_0^{(\mathbf W)}}
{s_{\mathbf W}^2}
\boldsymbol\nu\boldsymbol\nu^\top.
\end{equation}

These identities establish the relationship between the moments of the observed nonzero core and those of the underlying latent Tweedie vector. They provide the theoretical basis for the latent moment recovery developed in Section~\ref{sec:inference}.

\subsubsection{Zero-Affected Observation Mechanism}

Let $U$ be a Bernoulli random variable satisfying $U\sim\operatorname{Bernoulli}(\rho), 
0<\rho\leq 1$, independent of the common nonzero core $\mathbf W^+$. We define the zero-affected multivariate Tweedie vector
$\mathbf Z$ by
\begin{equation}\label{eq:zero_affected_Z}
\mathbf Z
\overset{d}{=}
U\mathbf W^+
=
\begin{cases}
\mathbf 0, & U=0,\\[0.3em]
\mathbf W^+, & U=1.
\end{cases}
\end{equation}
Here, $\rho = \Pr(U=1) = \Pr(\mathbf Z\neq\mathbf 0)$ denotes the observation-level nonzero probability, i.e. the probability that the zero-affected vector takes a nonzero value. 

Under \eqref{eq:zero_affected_Z}, the probability mass at the all-zero vector is $1-\rho$, while the density of $\mathbf Z$ for $\mathbf z\neq\mathbf 0$ is $\rho f_{\mathbf W^+}(\mathbf z)$.
Let $v=\mathbf 1_{\{\mathbf z=\mathbf 0\}}.$ The resulting mixed mass-density of $\mathbf Z$ can be expressed as
\begin{equation}\label{eq:general_zero_affected_density}
f_{\mathbf Z}(\mathbf z)
=
(1-\rho)^v
\left[
\rho
\frac{f_{\mathbf W}(\mathbf z)}
{s_{\mathbf W}}
\right]^{1-v}.
\end{equation}
A key property of this construction is that the conditional distribution of the nonzero observations does not depend on the observation-level parameter $\rho$. Indeed, for $\mathbf z\neq\mathbf 0$,
\begin{equation}\label{eq:conditional_nonzero_Z}
f_{\mathbf Z\mid\mathbf Z\neq\mathbf 0}(\mathbf z)
=
\frac{f_{\mathbf Z}(\mathbf z)}
{\Pr(\mathbf Z\neq\mathbf 0)}
=
f_{\mathbf W^+}(\mathbf z)
=
\frac{f_{\mathbf W}(\mathbf z)}
{s_{\mathbf W}}.
\end{equation}
Equivalently,
\begin{equation}\label{eq:conditional_nonzero_identity}
\mathbf Z\mid\mathbf Z\neq\mathbf 0
\overset{d}{=}
\mathbf W^+.
\end{equation}

Thus, all zero-affected observation regimes share the same conditional nonzero distribution. The parameter $\rho$ controls the probability assigned to the all-zero state without altering the distribution of nonzero outcomes. This separation provides the basis for the two-stage inference procedure in Section~\ref{sec:inference}.

\paragraph{Moments of the zero-affected vector.}

By \eqref{eq:zero_affected_Z} and the independence of $U$ and $\mathbf W^+$, the first two moments of $\mathbf Z$ follow from the nonzero-core identities in Section~\ref{subsubsec:nonzero core}. In particular,
\begin{equation}\label{eq:zero_affected_mean}
E(\mathbf Z)
=
\rho E(\mathbf W^+)
=
\frac{\rho}{s_{\mathbf W}}
\boldsymbol\nu,
\end{equation}
and
\begin{equation}\label{eq:zero_affected_second_moment}
E(\mathbf Z\mathbf Z^\top)
=
\frac{\rho}{s_{\mathbf W}}
\left(
\boldsymbol\Sigma_{\mathbf W}
+
\boldsymbol\nu\boldsymbol\nu^\top
\right).
\end{equation}
Therefore,
\begin{equation}\label{eq:zero_affected_covariance}
\operatorname{Cov}(\mathbf Z)
=
\frac{\rho}{s_{\mathbf W}}
\boldsymbol\Sigma_{\mathbf W}
+
\frac{\rho(s_{\mathbf W}-\rho)}
{s_{\mathbf W}^2}
\boldsymbol\nu\boldsymbol\nu^\top.
\end{equation}

\subsubsection{Observation Regimes and Special Cases}

Recall that $s_{\mathbf W}$ denotes the intrinsic nonzero probability of the latent common-shock Tweedie vector $\mathbf W$, whereas $\rho$ represents the observed nonzero probability under \eqref{eq:zero_affected_Z}. The relationship between $\rho$ and $s_{\mathbf W}$ determines the zero-modification regime. 

\paragraph{Case 1: Type I zero-inflated multivariate Tweedie.}

When
\[
0<\rho<s_{\mathbf W},
\]
the observed all-zero probability exceeds the intrinsic all-zero probability, since
\[
1-\rho>\pi_0^{(\mathbf W)}.
\]

Define the zero-inflation parameter $\pi_0$, representing the additional structural-zero probability, as
\[
\pi_0
=
1-\frac{\rho}{s_{\mathbf W}},
\qquad 0<\pi_0<1.
\]
Equivalently,
\begin{equation}\label{eq:rho_zimtw_case}
\rho
=
(1-\pi_0)s_{\mathbf W}.
\end{equation}
Substituting this relation into the unified density
\eqref{eq:general_zero_affected_density} gives
\begin{equation}\label{eq:zimtw_density_piecewise}
f_{\mathbf Z}(\mathbf z)
=
\begin{cases}
\pi_0+(1-\pi_0)\pi_0^{(\mathbf W)},
& \mathbf z=\mathbf 0,\\[0.4em]
(1-\pi_0)f_{\mathbf W}(\mathbf z),
& \mathbf z\neq\mathbf 0.
\end{cases}
\end{equation}
This is the zero-inflated multivariate Tweedie model. Here, $\pi_0$ represents the additional structural-zero probability, whereas $\pi_0^{(\mathbf W)}$ denotes the intrinsic all-zero probability arising from the compound Poisson mechanism of the latent Tweedie vector.

\paragraph{Case 2: Ordinary common-shock multivariate Tweedie.}

When
\[
\rho=s_{\mathbf W},
\]
the observed all-zero probability equals the intrinsic all-zero probability,
\[
\Pr(\mathbf Z=\mathbf 0)
=
\pi_0^{(\mathbf W)}.
\]

For $\mathbf z\neq\mathbf 0$, the unified density reduces to $f_{\mathbf Z}(\mathbf z)=f_{\mathbf W}(\mathbf z)$.
Consequently,
\begin{equation}\label{eq:ordinary_mtw_special_case}
\mathbf Z\overset{d}{=}\mathbf W.
\end{equation}

Thus, the ordinary common-shock multivariate Tweedie model is recovered when the observation mechanism does not modify the intrinsic zero probability.

\paragraph{Case 3: Type I zero-deflated multivariate Tweedie.}

When
\[
s_{\mathbf W}<\rho<1,
\]
the observed all-zero probability is smaller than the intrinsic all-zero probability,
\[
1-\rho<\pi_0^{(\mathbf W)}.
\]

Define the zero-deflation parameter
\[
\delta
=
\frac{\rho-s_{\mathbf W}}
{1-s_{\mathbf W}},
\qquad 0<\delta<1.
\]
Equivalently,
\begin{equation}\label{eq:rho_zdmtw_case}
\rho
=
s_{\mathbf W}
+
(1-s_{\mathbf W})\delta.
\end{equation}
Substituting this relation into
\eqref{eq:general_zero_affected_density} gives
\begin{equation}\label{eq:zdmtw_density_piecewise}
f_{\mathbf Z}(\mathbf z)
=
\begin{cases}
(1-\delta)\pi_0^{(\mathbf W)},
& \mathbf z=\mathbf 0,\\[0.4em]
\dfrac{
s_{\mathbf W}+(1-s_{\mathbf W})\delta
}{
s_{\mathbf W}
}
f_{\mathbf W}(\mathbf z),
& \mathbf z\neq\mathbf 0.
\end{cases}
\end{equation}
This gives the Type I zero-deflated multivariate Tweedie model. The parameter $\delta$ controls the proportion of intrinsic all-zero probability mass redistributed to the common nonzero core.

\paragraph{Case 4: Type I zero-truncated multivariate Tweedie.}

At the boundary $\rho=1$, the observed distribution assigns no probability to the all-zero vector.
Therefore,
\begin{equation}\label{eq:ztmtw_special_case}
\mathbf Z
\overset{d}{=}
\mathbf W^+
=
\mathbf W\mid\mathbf W\neq\mathbf 0.
\end{equation}
Its density is
\begin{equation}\label{eq:ztmtw_density_special_case}
f_{\mathbf Z}(\mathbf z)
=
\frac{f_{\mathbf W}(\mathbf z)}
{s_{\mathbf W}},
\qquad
\mathbf z\neq\mathbf 0.
\end{equation}

When all-zero vectors are excluded by the sampling, selection or recording mechanism, this distribution corresponds to the Type I zero-truncated multivariate Tweedie model.

Taken together, these four regimes arise from the same zero-affected construction and differ only in the probability assigned to the all-zero state. By \eqref{eq:conditional_nonzero_identity}, they share the common conditional nonzero distribution $\mathbf W^+$. This unified representation separates the latent common-shock Tweedie process from the zero-affected observation mechanism, providing the foundation for the two-stage estimation procedure developed in Section~3.

\section{Two-Stage Inference for the Unified Framework}
\label{sec:inference}

We develop a unified two-stage inference procedure for the ZAMTw framework introduced in Section~\ref{sec:framework}. Stage I uses conditional generalised method of moments (GMM) to estimate the latent Tweedie parameters and common-shock dependence structure from non-all-zero observations. Stage II identifies the observation-level zero mechanism by comparing the observed nonzero probability with its intrinsic counterpart implied by the fitted latent model. This strategy accommodates both Type~I zero-truncated and zero-retained sampling within a common estimation framework.

\subsection{Data Decomposition and Two-Stage Estimation Strategy}
\label{subsec:data for inference}
Let $D_n=\{(\mathbf z_i,\mathbf x_i):i=1,\ldots,n\}$ denote a sample of independent observations, where $\mathbf z_i=(z_{i1},\ldots,z_{im})^\top$ is the observed zero-affected response vector and $\mathbf x_i=(1,x_{i1},\ldots,x_{iq})^\top \in\mathbb R^{q+1}$ is the corresponding regression design vector, with $x_{i0}=1$ representing the intercept.

Define $R_i=\mathbf 1_{\{\mathbf z_i\neq\mathbf 0\}}, \mathcal I_+=\{i:R_i=1\},$ and let $\mathcal D_n^+ = \{(\mathbf z_i,\mathbf x_i):i\in\mathcal I_+\}$ denote the non-all-zero subsample. The conditioning operates at the full-vector level, so for every $i\in\mathcal I_+$, $z_{ij}=0$ is possible for some $j$ values, but not all, when $j=1, \ldots, m$.
Let \(n_+=|\mathcal I_+|\) denote the number of non-all-zero observations.

\paragraph{Regression parameterisation.}
We extend the latent common-shock Tweedie construction of Section~\ref{sec:framework} by allowing the idiosyncratic mean of margin $j$ to depend on covariates through
\begin{equation}\label{eq:regression_mu_ij}
\mu_{ij}
=
\exp(\mathbf x_i^\top\boldsymbol\beta_j),
\qquad
j=1,\ldots,m.
\end{equation}
Following the compound-Poisson intensity representation \eqref{eq:lambda_components}, define
\[
\lambda_{ij}
=
\frac{\mu_{ij}^{2-p}}
{\phi_j(2-p)},
\qquad
\Lambda_i
=
\sum_{j=1}^m\lambda_{ij}.
\]
For common-shock intensity $\lambda_0$, the intrinsic all-zero probability of the latent vector $\mathbf W_i$ is
\begin{equation}\label{eq:pi0W_i_section3}
\pi_{0i}^{(\mathbf W)}
=
\Pr(\mathbf W_i=\mathbf0\mid\mathbf x_i)
=
\exp[-(\lambda_0+\Lambda_i)],
\end{equation}
with corresponding intrinsic nonzero probability
\begin{equation}\label{eq:s_i_section3}
s_i
=
1-\pi_{0i}^{(\mathbf W)}.
\end{equation}
To extend the loading specification in Section~\ref{sec:framework} to the regression setting, we use a single loading \(a_j\) for all observations within margin \(j\). To obtain a representative portfolio-level loading, we replace the observation-specific idiosyncratic mean in the loading formula by a reference mean that reflects the covariate distribution of the portfolio. Specifically, given a fixed reference covariate set 
\(\{\mathbf x_\ell^{\mathrm{ref}}\}_{\ell=1}^{n_{\mathrm{ref}}}\), 
define
\begin{equation}\label{eq:gmm_reference_mean}
\mu_j^\star
=
\frac{1}{n_{\mathrm{ref}}}
\sum_{\ell=1}^{n_{\mathrm{ref}}}
\exp\!\left(
(\mathbf x_\ell^{\mathrm{ref}})^{\top}\boldsymbol\beta_j
\right),
\qquad j=1,\ldots,m.
\end{equation}
The common-shock loading is then specified as
\begin{equation}\label{eq:regression_portfolio_loading}
a_j
=
\left(
\frac{\mu_0}{\mu_j^\star}
\right)^{1-p},
\qquad j=1,\ldots,m.
\end{equation}
Thus, \(\mu_{ij}\) varies across observations, whereas \(a_j\) is fixed within each margin. The reference covariate set remains fixed throughout estimation, while \(\mu_j^\star\) and \(a_j\) are updated with the candidate parameters.

By \eqref{eq:conditional_nonzero_identity}, the conditional distribution of the non-all-zero observations coincides with the common nonzero core and does not depend on \(\rho_i\). Subject to identification, the latent parameters can therefore be estimated from \(\mathcal D_n^+\) without prior classification of the observation-level zero mechanism. This enables the following unified two-stage estimation process.
\subsection{Stage I: Conditional GMM Estimation of the Common Nonzero Core}

Stage~I estimates the latent Tweedie parameters $\boldsymbol\theta
=
\left(
p,
\boldsymbol\beta_1^\top,\ldots,\boldsymbol\beta_m^\top,
\phi_1,\ldots,\phi_m,
S_0,M_c
\right)^\top,$ where \(S_0\) and \(M_c\) are the common-shock moment parameters defined in \eqref{eq:common_shock_S0_Mc_definition}, from the non-all-zero sample \(\mathcal D_n^+\) using conditional GMM. The moment restrictions account explicitly for conditioning on the non-all-zero event and combine information from claim amounts and zero patterns.
\subsubsection{Latent Moment Specification}
\label{subsubsec:latent_moment}

We first consider the positive common-shock case, with \(1<p<2\), \(\phi_j>0\), \(S_0>0\), and \(M_c>0\). The no-common-shock specification is treated separately thereafter. Using the portfolio-level loading \eqref{eq:regression_portfolio_loading}, with \(\mu_j^\star\) defined in \eqref{eq:gmm_reference_mean}, the common-shock contributions satisfy
\[
a_j\mu_0
=
S_0(\mu_j^\star)^{p-1},
\qquad
a_ja_k\phi_0\mu_0^p
=
M_c(\mu_j^\star)^{p-1}(\mu_k^\star)^{p-1}.
\]
The additive construction and independence of its components therefore give \begin{align}
\nu_{ij}
&:=
E(W_{ij}\mid\mathbf x_i)
=
\mu_{ij}
+
S_0(\mu_j^\star)^{p-1},
\label{eq:gmm_latent_mean}\\
V_{ij}
&:=
\operatorname{Var}(W_{ij}\mid\mathbf x_i)
=
\phi_j\mu_{ij}^{p}
+
M_c(\mu_j^\star)^{2p-2},
\label{eq:gmm_latent_variance}\\
C_{ijk}
&:=
\operatorname{Cov}(W_{ij},W_{ik}\mid\mathbf x_i)
=
M_c(\mu_j^\star)^{p-1}(\mu_k^\star)^{p-1},
\qquad j\neq k.
\label{eq:gmm_latent_covariance}
\end{align}
Here \(\mu_{ij}\) is the idiosyncratic mean, while \(\nu_{ij}\) also includes the common-shock contribution. The corresponding second raw moments are
\begin{align}
E(W_{ij}^{2}\mid\mathbf x_i)
&=
\nu_{ij}^{2}+V_{ij},
\label{eq:gmm_latent_second_moment}\\
E(W_{ij}W_{ik}\mid\mathbf x_i)
&=
\nu_{ij}\nu_{ik}+C_{ijk},
\qquad j\neq k.
\label{eq:gmm_latent_cross_moment}
\end{align}
Detailed derivations of
\eqref{eq:gmm_latent_mean}--\eqref{eq:gmm_latent_cross_moment}
are provided in Appendix~\ref{app:latent_moments}.

In addition to these amount-based moments, we use latent zero probabilities to construct conditional zero-pattern restrictions. Using the intensities defined in Section~\ref{subsec:data for inference}, with $\lambda_0=\frac{S_0^2}{(2-p)M_c}$, the marginal and pairwise zero probabilities are
\begin{align}
q_{ij}
&:=
\Pr(W_{ij}=0\mid\mathbf x_i)
=
\exp[-(\lambda_0+\lambda_{ij})],
\label{eq:gmm_latent_marginal_zero}\\
q_{ijk}
&:=
\Pr(W_{ij}=W_{ik}=0\mid\mathbf x_i)
=
\exp[-(\lambda_0+\lambda_{ij}+\lambda_{ik})],
\qquad j<k.
\label{eq:gmm_latent_pairwise_zero}
\end{align}

Under the no-common-shock specification, \(W_{ij}=Y_{ij}\) and so \(S_0=M_c=\lambda_0=0\). The preceding moment and zero-probability expressions then apply with the common-shock contributions removed; the ratio defining \(\lambda_0\) is not evaluated at this boundary.

Together with the intrinsic nonzero probability \(s_i\) defined in Section~\ref{subsec:data for inference}, these latent quantities provide the conditional moment restrictions developed next.
\subsubsection{Conditional Moment Restrictions}
\label{subsubsec:con_moment_restriction}
To estimate the latent parameters from \(\mathcal D_n^+\), we compare observed claim statistics with their model-implied expectations conditional on \(R_i=1\). We select first and second claim amount moments and zero-pattern probabilities because they are analytically available under the common-shock construction and capture complementary features of claim magnitudes and joint zero occurrence. Using \eqref{eq:conditional_nonzero_identity} and the latent quantities in Section~\ref{subsubsec:latent_moment}, define the following residuals
\begin{align}
r_{ij}^{(1)}(\boldsymbol\theta)
&=
Z_{ij}-\frac{\nu_{ij}}{s_i},
\label{eq:gmm_residual_first}\\
r_{ij}^{(2)}(\boldsymbol\theta)
&=
Z_{ij}^{2}-\frac{\nu_{ij}^{2}+V_{ij}}{s_i},
\label{eq:gmm_residual_second}\\
r_{ijk}^{(\times)}(\boldsymbol\theta)
&=
Z_{ij}Z_{ik}
-\frac{\nu_{ij}\nu_{ik}+C_{ijk}}{s_i},
\qquad j<k,
\label{eq:gmm_residual_cross}\\
r_{ij}^{(0)}(\boldsymbol\theta)
&=
\mathbf1\{Z_{ij}=0\}
-\frac{q_{ij}-\pi_{0i}^{(W)}}{s_i},
\label{eq:gmm_residual_marginal_zero}\\
r_{ijk}^{(00)}(\boldsymbol\theta)
&=
\mathbf1\{Z_{ij}=Z_{ik}=0\}
-\frac{q_{ijk}-\pi_{0i}^{(W)}}{s_i},
\qquad j<k,
\label{eq:gmm_residual_pairwise_zero}
\end{align}
for \(i\in\mathcal I_+\), with \(j=1,\ldots,m\) in the marginal expressions. All quantities on the right-hand sides are evaluated at the candidate parameter \(\boldsymbol\theta\). When \(m=2\), omit the pairwise-zero residual $r_{ijk}^{(00)}(\boldsymbol\theta)$, since both components cannot be zero at the same time in \(\mathcal D_n^+\). Each residual defined above compares an observed statistic with its model-implied conditional expectation. Detailed derivations are provided in Appendix~\ref{app:conditional_moments}.

At the true parameter,
\begin{equation}\label{eq:gmm_conditional_residual_restriction}
E\!\left[
\mathbf r_i(\boldsymbol\theta_0)
\mid\mathbf x_i,R_i=1
\right]
= \mathbf0,
\end{equation}
where $\mathbf r_i(\boldsymbol\theta_0)$ is the vector of residuals under the true parameter scenario and $\mathbf 0\in\mathbb R^K$ denotes the zero vector and $K$ is the number of scalar moment functions.

To incorporate the regression covariates into estimation, we multiply the residuals by selected components of the design vector $\mathbf x_i$, including the intercept. Following the conditional moment framework discussed by \citet{Chamberlain1987} and \citet{Newey1993}, these covariates serve as instruments. Stacking the instrumented residuals defines a vector of moment functions, following the GMM framework of \citet{Hansen1982},
\begin{equation}
\mathbf g_i^+(\boldsymbol\theta)
=
\begin{pmatrix}
\mathbf r_i(\boldsymbol\theta)\\
x_{i1}\mathbf r_i(\boldsymbol\theta)\\
\vdots\\
x_{iq}\mathbf r_i(\boldsymbol\theta)
\end{pmatrix},
\end{equation}
where $\mathbf r_i(\boldsymbol\theta)$ contains the residuals defined above and the first block corresponds to the intercept $x_{i0}=1$.

At the true parameter, the resulting population moment conditions are
\begin{equation}\label{eq:gmm_population_moments}
E\!\left[
\mathbf g_i^+(\boldsymbol\theta_0)
\mid R_i=1
\right]
=
\mathbf0.
\end{equation}
The derivation and integrability conditions are given in Appendix~\ref{app:instrumented_moments}.  We assume that $\boldsymbol\theta_0$ is the unique parameter value satisfying the population moment conditions in \eqref{eq:gmm_population_moments}.
\subsubsection{One-Step Conditional GMM Estimation}

Using the moment vector defined in Section~\ref{subsubsec:con_moment_restriction}, we calculate the sample moments over the non-all-zero
observations: \begin{equation}\label{eq:gmm_sample_moments}
\overline{\mathbf g}_{n_+}^{+}(\boldsymbol\theta)
=
\frac{1}{n_+}
\sum_{i\in\mathcal I_+}
\mathbf g_i^+(\boldsymbol\theta).
\end{equation}
The population counterparts equal zero at the true parameter, as stated in \eqref{eq:gmm_population_moments}. We therefore estimate the parameters by making these sample moments jointly closest to zero.

Since the moment conditions involve five categories of values, e.g., claim amounts, squared amounts, cross-products and zero indicators, their numerical scales differ substantially across these categories. The inclusion of covariate instruments introduces further scale differences.
We standardise sample moments using empirical scales defined in \eqref{eq:gmm_empirical_scales} before optimisation. 

Let \(K\) be the number of retained scalar moment conditions. For moment condition \(\ell=1, \ldots, K\), let \(H_{i\ell}\) denote the observed statistic multiplied by its instrument. Across the five categories, these quantities are
\[
x_{ih}Z_{ij},\qquad
x_{ih}Z_{ij}^{2},\qquad
x_{ih}Z_{ij}Z_{ik},\qquad
x_{ih}\mathbf1\{Z_{ij}=0\},\qquad
x_{ih}\mathbf1\{Z_{ij}=Z_{ik}=0\},
\]
respectively.
Thus, \(H_{i\ell}\) contains only observed data and does not depend on the candidate parameter.
Define
\begin{equation}\label{eq:gmm_empirical_scales}
d_\ell
=
\max\left\{
\widehat{\operatorname{SD}}_{+}(H_{i\ell}),
c_\ell
\right\},
\qquad \ell=1,\ldots,K,
\end{equation}
where \(\widehat{\operatorname{SD}}_{+}()\) is the empirical standard deviation function over \(i\in\mathcal I_+\). The prespecified constant \(c_\ell>0\) prevents division by a zero or very small empirical standard deviation. It is a numerical safeguard, not an estimated model parameter, and its value is reported with the implementation. 
The resulting weighting matrix is
\begin{equation}\label{eq:gmm_diagonal_weighting}
\mathbf A_{n_+}
=
\operatorname{diag}(d_1^{-2},\ldots,d_K^{-2}).
\end{equation}
These scales remain fixed during the optimisation. 

This standardisation adjusts for differences in units and empirical variability; it does not use the full covariance structure of the moment residuals and is not claimed to be optimal. Alternative GMM estimation and weighting strategies have been investigated in the literature, including their finite-sample properties \citep{Hansen1996}.

The one-step conditional GMM estimator is
\begin{equation}\label{eq:gmm_estimator}
\widehat{\boldsymbol\theta}
\in
\arg\min_{\boldsymbol\theta\in\mathcal T}
Q_{n_+}(\boldsymbol\theta),
\end{equation}
where \(\mathcal T\) is the feasible parameter space specified in Section~\ref{subsubsec:latent_moment} and
\begin{equation}
Q_{n_+}(\boldsymbol\theta)
=
\overline{\mathbf g}_{n_+}^{+}(\boldsymbol\theta)^\top
\mathbf A_{n_+}
\overline{\mathbf g}_{n_+}^{+}(\boldsymbol\theta)
=
\sum_{k=1}^{K}
\left[
\frac{
\overline g_{n_+,k}^{+}(\boldsymbol\theta)
}{d_k}
\right]^2.\label{eq:gmm_objective}
\end{equation}
Thus, the estimator minimises the sum of squared, standardised sample moment discrepancies. The common power, marginal regression and dispersion parameters, and common-shock moment parameters are estimated jointly.

The term `one-step' refers to the use of a single weighting matrix without updating it from a preliminary parameter estimate. Numerical optimisation may still require multiple iterations. We enforce the parameter constraints during optimisation and use multiple starting points, retaining the converged solution with the smallest objective value. Initial values are constructed using preliminary marginal Tweedie fits and admissible starting values for the common-shock parameters. Numerical bounds and convergence tolerances are specified in the simulation and empirical implementations.

\subsubsection{Common-Shock Parameter Recovery and Stage I Outputs}

For the positive common-shock specification, the fitted moment parameters are used to recover
\begin{equation}\label{eq:gmm_common_shock_recovery}
\widehat\mu_0
=
\widehat S_0^{\,1/(2-\widehat p)},
\qquad
\widehat\phi_0
=
\frac{\widehat M_c}{\widehat S_0},
\qquad
\widehat\lambda_0
=
\frac{\widehat S_0^{\,2}}
{(2-\widehat p)\widehat M_c}.
\end{equation}
The corresponding portfolio-level loadings are given by
\begin{equation}\label{eq:gmm_loading_recovery}
\widehat a_j
=
\left(
\frac{\widehat\mu_0}{\widehat\mu_j^\star}
\right)^{1-\widehat p},
\qquad j=1,\ldots,m,
\end{equation}
where \(\widehat\mu_j^\star\) is obtained by evaluating \eqref{eq:gmm_reference_mean} at \(\widehat{\boldsymbol\beta}_j\). These quantities are obtained directly from the joint GMM estimates through algebraic transformations, without requiring additional optimisation.

The fitted positive common-shock specification is first screened for proximity to the no-common-shock boundary and potential numerical instability. If the prescribed screening criteria are triggered, a restricted specification is additionally fitted under $S_0=M_c=\lambda_0=0$.

Under this restriction, the remaining parameters \(p,\{\boldsymbol\beta_j,\phi_j\}_{j=1}^{m}\) are re-estimated using the conditional GMM procedure. The recovery formulas in \eqref{eq:gmm_common_shock_recovery} and \eqref{eq:gmm_loading_recovery} are not applied, and the parameters \(\mu_0,\phi_0,a_j\) are not reported.

When screening is triggered, the positive and restricted specifications are compared using the same moment conditions and a common weighting matrix. The assessment considers the GMM objective values, stability across starting points, and proximity to numerical parameter bounds. The restricted specification is selected if it achieves comparable or better moment fit under the prescribed numerical criteria; otherwise, the positive common-shock specification is retained. If screening is not triggered, the positive specification is retained without fitting the restricted model. These screening and selection criteria serve as numerical diagnostics rather than a formal test for the presence of a common shock. Their implementation is detailed in Section~\ref{subsec:simulation_design}.

Based on the selected Stage~I specification, we define
\begin{equation}\label{eq:gmm_fitted_idiosyncratic_intensities}
\widehat\mu_{ij}
=
\exp(\mathbf x_i^\top\widehat{\boldsymbol\beta}_j),
\qquad
\widehat\lambda_{ij}
=
\frac{\widehat\mu_{ij}^{\,2-\widehat p}}
{\widehat\phi_j(2-\widehat p)},
\qquad
\widehat\Lambda_i
=
\sum_{j=1}^{m}\widehat\lambda_{ij}.
\end{equation}
The fitted intrinsic nonzero probability for observation \(i\), \(i=1,\ldots,n\), is then
\begin{equation}\label{eq:gmm_fitted_intrinsic_nonzero}
\widehat s_i
=
1-\exp[-(\widehat\lambda_0+\widehat\Lambda_i)],
\end{equation}
where \(\widehat\lambda_0=0\) if the restricted no-common-shock specification is selected. All these quantities are computed using the parameter estimates from the selected specification.

Stage~I thus yields the selected latent specification, its fitted parameters, and the corresponding intrinsic nonzero probabilities. These estimates are held fixed in Stage~II, which identifies the observation-level zero mechanism.

\subsection{Stage II: Identification of the Zero Mechanism}
\label{subsec:stage2_zero_mechanism}

Stage I provides the fitted intrinsic nonzero probabilities $\widehat s_i$ in \eqref{eq:gmm_fitted_intrinsic_nonzero}. Stage II determines the observation-level zero-affected mechanism based on the sampling scheme and the observed zero information. Under Type~I zero truncation, all-zero vectors are excluded by design. For zero-retained data, the observation-level nonzero probabilities are estimated and compared with $\widehat s_i$ to determine the fitted zero regime.

\paragraph{Step 1: Observation scheme and estimation of the nonzero probability.}

If all-zero vectors are excluded by the sampling or recording mechanism, then $\rho_i = \Pr(\mathbf Z_i\neq\mathbf0\mid\mathbf x_i) = 1$, and the data follow the Type~I zero-truncated regime. In this case, no additional model for \(\rho_i\) is required.

When all-zero vectors are retained, the observation-level nonzero probability is modelled as
\begin{equation}\label{eq:stage2_rho_logistic}
\rho_i
=
\Pr(R_i=1\mid\mathbf x_i)
=
\operatorname{logit}^{-1}
\left(
\mathbf x_i^\top\boldsymbol\gamma
\right).
\end{equation}
The parameter vector \(\boldsymbol\gamma\) is estimated by maximising the binary log-likelihood
\begin{equation}\label{eq:stage2_rho_likelihood}
\ell_\rho(\boldsymbol\gamma)
=
\sum_{i=1}^n
\left[
R_i\log\rho_i
+
(1-R_i)\log(1-\rho_i)
\right].
\end{equation}
Denoting the resulting estimate by $\widehat{\boldsymbol\gamma}
=\arg\max_{\boldsymbol\gamma} \ell_\rho(\boldsymbol\gamma)$, the fitted observation-level nonzero probabilities are 
\begin{equation}\label{eq:stage2_rho_hat}
\widehat\rho_i
=
\operatorname{logit}^{-1}
\left(
\mathbf x_i^\top\widehat{\boldsymbol\gamma}
\right),
\qquad
i=1,\ldots,n.
\end{equation}

Throughout Stage~II, the Stage-I quantities \(\widehat p\), \(\{\widehat{\boldsymbol\beta}_j,\widehat\phi_j\}_{j=1}^m\), and \(\widehat\lambda_0\) are held fixed.

\paragraph{Step 2: Classification of the zero-retained regime.}

For zero-retained data, the fitted observation-level nonzero probabilities \(\widehat\rho_i\) are compared with the fitted intrinsic nonzero probabilities \(\widehat s_i\). Under the zero-affected construction introduced in Section~\ref{sec:framework}, the three zero-retained regimes are characterised by
\[
\rho_i=s_i
\qquad\Longleftrightarrow\qquad
\text{ordinary retained Tweedie},
\]
\[
\rho_i<s_i
\qquad\Longleftrightarrow\qquad
\text{zero inflation},
\]
\[
\rho_i>s_i
\qquad\Longleftrightarrow\qquad
\text{zero deflation}.
\]

Under zero inflation, the observation-level nonzero probability satisfies $\rho_i = (1-\pi_{0i})s_i$, which gives the fitted zero-inflation probability
\begin{equation}\label{eq:stage2_pi0_hat}
\widehat\pi_{0i}
=
1-
\frac{\widehat\rho_i}{\widehat s_i},
\qquad
0\leq\widehat\pi_{0i}<1.
\end{equation}
Similarly, under zero deflation, $\rho_i = s_i+(1-s_i)\delta_i$, yielding the fitted zero-deflation probability
\begin{equation}\label{eq:stage2_delta_hat}
\widehat\delta_i
=
\frac{
\widehat\rho_i-\widehat s_i
}{
1-\widehat s_i
},
\qquad
0\leq\widehat\delta_i<1.
\end{equation}

Stage~II thus identifies the observation-level zero-affected mechanism while preserving the latent Tweedie estimates obtained in Stage~I. For zero-retained data, it yields the fitted nonzero probabilities \(\{\widehat\rho_i\}_{i=1}^n\) and, where applicable, the implied zero-inflation or zero-deflation parameters. Together with the intrinsic nonzero probabilities \(\{\widehat s_i\}_{i=1}^n\), these estimates characterise the fitted zero-affected observation mechanism.

The unified two-stage parameter estimation procedure is summarised in the following Algorithm~\ref{alg:two_stage_estimation}.
\newpage
\begin{breakablealgorithm}
\caption{Two-stage estimation of the ZAMTw model}
\label{alg:two_stage_estimation}

\begin{algorithmic}[1]

\Require Observed data \(\mathcal D_n\), reference covariates, and numerical optimisation settings.

\Ensure Fitted latent parameters, \(\{\widehat s_i\}_{i=1}^{n}\), and the fitted observation-level zero mechanism.

\State \textbf{Prepare the data.}
Define \(R_i=\mathbf1\{\mathbf z_i\neq\mathbf0\}\), \(\mathcal I_+=\{i:R_i=1\}\), and \(n_+=|\mathcal I_+|\). Construct the non-all-zero subsample \(\mathcal D_n^+\).

\State \textbf{Construct moments and weights.}
Form residuals from the conditional first, second, and cross-moments, and the marginal and pairwise zero probabilities. Multiply each residual by the regression covariates, including the intercept, to obtain \(\mathbf g_i^+(\boldsymbol\theta)\). Omit the pairwise-zero residual when \(m=2\). Compute empirical scales \(d_\ell\), $\ell=1, \ldots, K$, and fix
\[
\mathbf A_{n_+}
=
\operatorname{diag}(d_1^{-2},\ldots,d_K^{-2}).
\]

\State \textbf{Stage I: Joint GMM estimation.}
Jointly estimate
\[
\boldsymbol\theta
=
\left(
p,\boldsymbol\beta_1^\top,\ldots,
\boldsymbol\beta_m^\top,
\phi_1,\ldots,\phi_m,S_0,M_c
\right)^\top
\]
by solving
\[
\widehat{\boldsymbol\theta}
\in
\arg\min_{\boldsymbol\theta\in\mathcal T}
\overline{\mathbf g}_{n_+}^{+}(\boldsymbol\theta)^\top
\mathbf A_{n_+}
\overline{\mathbf g}_{n_+}^{+}(\boldsymbol\theta),
\]
where
$\overline{\mathbf g}_{n_+}^{+}(\boldsymbol\theta)
=
\frac1{n_+}
\sum_{i\in\mathcal I_+}
\mathbf g_i^+(\boldsymbol\theta).$
Use multiple starting points and retain the converged solution with the smallest objective value.

\State \textbf{Assess the common-shock component and recover Stage-I outputs.}
Recover \(\widehat\mu_0,\widehat\phi_0,\widehat\lambda_0\) and \(\widehat a_j\). If boundary screening is triggered, refit under \(S_0=M_c=\lambda_0=0\) and select between the positive and restricted specifications using the prescribed GMM-fit and stability criteria; otherwise, retain the positive specification. Using the selected estimates, calculate \(\widehat\Lambda_i\) and \(\widehat s_i\).

\State \textbf{Stage II: Determine the zero mechanism.}
Hold the selected Stage-I estimates fixed. If all-zero vectors are excluded by design, set \(\rho_i\equiv1\) and report Type~I zero truncation. Otherwise, estimate \(\widehat\rho_i\) by Bernoulli logistic regression of \(R_i\) on \(\mathbf x_i\), and classify the zero-retained regime by comparing \(\widehat\rho_i\) with \(\widehat s_i\) using the prescribed criterion and tolerance. For the corresponding fitted direction, calculate
\[
\widehat\pi_{0i}
=
1-\frac{\widehat\rho_i}{\widehat s_i}
\quad\text{(inflation)},
\qquad
\widehat\delta_i
=
\frac{\widehat\rho_i-\widehat s_i}{1-\widehat s_i}
\quad\text{(deflation)}.
\]

\end{algorithmic}
\end{breakablealgorithm}

\section{Simulation Studies}
\label{sec:simulation}
\subsection{Simulation Design}
\label{subsec:simulation_design}

In this section, we conduct Monte Carlo experiments to evaluate the finite-sample performance of the proposed two-stage estimation procedure. The simulation studies focus on three aspects: the recovery of latent Tweedie and common-shock parameters, the numerical assessment of common-shock dependence, and the identification of zero-affected observation regimes. Two experiments are considered, corresponding to the presence and absence of common-shock dependence, with three zero-affected scenarios in each experiment. For each of the six scenarios, we generate $n=10{,}000$ observations and repeat the experiment $R=200$ times.

We consider a trivariate ZAMTw model with common-shock dependence $W_{ij}=a_jY_{i0}+Y_{ij}, j=1,2,3,$ where the idiosyncratic components are mutually independent and independent of the common-shock component. All components share the power parameter \(p=1.5\). The idiosyncratic means are specified through the log-link regression
\[
\mu_{ij}
=
\exp(\boldsymbol{x}_i^\top\boldsymbol{\beta}_j),
\]

where
\[
\mathbf{x}_i
=
(1,X_{i1},X_{i2})^\top,
\qquad
X_{i1}\sim N(0,1),
\qquad
X_{i2}\sim\operatorname{Bernoulli}(0.5).
\]

The regression coefficients and idiosyncratic dispersion parameters are fixed at
\[
\mathbf B
=
\begin{pmatrix}
\log 2 & \log 2.5 & \log 1.8\\
0.20 & -0.15 & 0.10\\
0.15 & 0.20 & -0.10
\end{pmatrix},
\qquad
(\phi_1,\phi_2,\phi_3)=(12,14,10),
\]
where the \(j\)-th column of \(\mathbf B\) corresponds to \(\boldsymbol{\beta}_j\).

In Experiment 1, we set the common-shock intensity to \(\lambda_0=0.35\) and the common-shock mean to \(\mu_0=1\). The corresponding dispersion parameter is
\[
\phi_0
=
\frac{\mu_0^{2-p}}{\lambda_0(2-p)}
=
5.7143.
\]
The common-shock loadings are defined by
\[
a_j
=
\left(
\frac{\mu_0}{\mu_j^\star}
\right)^{1-p},
\qquad j=1,2,3,
\]
where \(\mu_j^\star\) is the average idiosyncratic mean over a fixed reference sample of 5,000 covariate vectors generated from the same covariate distribution.

In Experiment 2, we set \(\lambda_0=0\), so that the common-shock component is absent and \(W_{ij}=Y_{ij}\). 

For each experiment, we generate three zero-affected observation regimes using the common nonzero core
\[
\mathbf W_i^+
\overset{d}{=}
\mathbf W_i
\mid
\mathbf W_i\neq\mathbf 0.
\]
Specifically, the observed response is constructed as
\[
\mathbf Z_i
=
U_i\mathbf W_i^+,
\qquad
U_i\sim\operatorname{Bernoulli}(\rho_i),
\]
where \(U_i\) is independent of \(\mathbf W_i^+\) conditional on \(\boldsymbol{x}_i\). Let
\[
s_i
=
\Pr(\mathbf W_i\neq\mathbf 0
\mid\boldsymbol{x}_i)
=
1-\exp\left[
-\left(\lambda_0+\Lambda_i\right)
\right]
\]
denote the intrinsic nonzero probability, with
\(\Lambda_i=\sum_{j=1}^{3}\lambda_{ij}\). The observed nonzero probabilities are specified as
\[
\rho_i
=
\begin{cases}
s_i,
& \text{ordinary regime},\\[2pt]
0.7s_i,
& \text{zero-inflated regime},\\[2pt]
s_i+0.5(1-s_i),
& \text{zero-deflated regime}.
\end{cases}
\]

These specifications generate distinct observed zero frequencies while preserving the same conditional nonzero distribution within each common-shock scenario. The same two-stage estimation procedure is applied to every replication without using the true common-shock intensity in model fitting or selection.

In Stage I, the positive-common-shock model is first fitted using one-step conditional GMM. Numerical boundary screening is triggered when $\widehat\lambda_0<0.02$, $\widehat S_0<0.02$, or numerical instability is detected, including convergence failure, rank deficiency of the GMM Jacobian, or a parameter reaching a prescribed numerical bound. When screening is triggered, a restricted no-common-shock model with $S_0=M_c=\lambda_0=0$ is additionally fitted. The restricted model is selected if its GMM objective does not exceed 1.25 times that of the positive-common-shock model, provided that a near-boundary indication is present and the restricted fit converges. It is also selected if the positive fit fails but the restricted fit converges. Otherwise, the converged positive-common-shock model is retained. These criteria serve as numerical diagnostics rather than formal hypothesis tests.

In Stage II, the selected Stage I estimates are used to obtain the intrinsic nonzero probabilities $\widehat s_i$, while the observed nonzero probabilities $\widehat\rho_i$ are estimated by Bernoulli logistic regression. For each replication, the observation regime is identified using the average probability difference
\[
\overline d
=
\frac{1}{n}\sum_{i=1}^n
(\widehat\rho_i-\widehat s_i).
\]
The regime is classified as ordinary if $|\overline d|\leq0.02$, zero-inflated if $\overline d<-0.02$, and zero-deflated if $\overline d>0.02$.

The estimation accuracy is evaluated using the Monte Carlo bias and root mean squared error (RMSE). For a parameter \(\theta\) with true value \(\theta_0\), these are defined as
\[
\operatorname{Bias}(\widehat\theta)
=
\frac{1}{R}
\sum_{r=1}^{R}
(\widehat\theta^{(r)}-\theta_0),\qquad
\operatorname{RMSE}(\widehat\theta)
=
\left[
\frac{1}{R}
\sum_{r=1}^{R}
(\widehat\theta^{(r)}-\theta_0)^2
\right]^{1/2}.
\]
In addition, we report the numerical convergence rates, the frequencies of common-shock boundary screening and restricted-model selection, and the descriptive classification frequencies of the zero-affected regimes. The resulting evidence is presented separately for the positive-common-shock and no-common-shock experiments.

\subsection{Experiment 1: Positive Common-Shock Scenario}
\label{subsec:simulation_positive_shock}

In the first experiment, the common-shock intensity is set to \(\lambda_0=0.35\). Three observation regimes are considered to evaluate the ability of the proposed procedure to recover the latent parameters and identify zero-affected mechanisms in the presence of common-shock dependence.

Table~\ref{tab:simulation_positive_shock} reports the results from 200 Monte Carlo replications under each regime. Panel A summarises the Stage I parameter recovery results. Across all three regimes, the estimated power parameter and common-shock intensity exhibit small biases and RMSEs. The Monte Carlo biases of $\widehat p$ range from $-0.0016$ to $-0.0011$, while those of $\widehat\lambda_0$ range from $-0.0011$ to $-0.0007$. The idiosyncratic dispersion parameters and the common-shock parameters $\mu_0$ and $\phi_0$ also exhibit relatively small biases and RMSEs. The slightly larger RMSEs observed under zero inflation are consistent with the smaller effective nonzero sample size in this regime. For the common-shock assessment, none of the 600 replications triggers the prescribed numerical screening criteria. Consequently, the positive common-shock specification is retained in all replications, suggesting stable estimation of the common-shock component under the present positive-intensity setting.

Panel B reports the Stage II results. Under ordinary sampling, the fitted intrinsic and observation-level nonzero probabilities are nearly identical. Under zero inflation and zero deflation, the Monte Carlo averages of the fitted probability gap \(\overline d\) are \(-0.1981\) and \(0.1673\), respectively, consistent with the corresponding zero-affected mechanisms. The descriptive classification rates are \(81.5\%\), \(100\%\), and \(100\%\) for the ordinary, zero-inflated, and zero-deflated regimes, respectively. The lower classification rate under ordinary sampling reflects the sensitivity of near-zero probability differences to sampling variability and the prescribed classification tolerance.

Overall, Experiment 1 demonstrates that the proposed two-stage procedure accurately recovers the latent Tweedie parameters and effectively distinguishes among the three observation regimes in the presence of common-shock dependence.

\begin{table}[htbp]
\centering
\caption{Monte Carlo results for the positive common-shock
scenario (\(\lambda_0=0.35\), \(R=200\)).}
\label{tab:simulation_positive_shock}
\small
\begin{tabular}{llrrrrrr}
\toprule
& & \multicolumn{2}{c}{Ordinary}
  & \multicolumn{2}{c}{Zero-inflated}
  & \multicolumn{2}{c}{Zero-deflated} \\
\cmidrule(lr){3-4}
\cmidrule(lr){5-6}
\cmidrule(lr){7-8}
Parameter & True
& Bias & RMSE
& Bias & RMSE
& Bias & RMSE \\
\midrule
\multicolumn{8}{l}{\textit{Panel A: Stage I parameter recovery}} \\
\(p\)          & 1.5000  & -0.0016 & 0.0089 & -0.0013 & 0.0113 & -0.0011 & 0.0082 \\
\(\lambda_0\)  & 0.3500  & -0.0008 & 0.0094 & -0.0011 & 0.0111 & -0.0007 & 0.0090 \\
\(\phi_1\)     & 12.0000 & -0.0284 & 0.4443 &  0.0242 & 0.5183 & -0.0373 & 0.3935 \\
\(\phi_2\)     & 14.0000 & -0.0040 & 0.5358 &  0.0454 & 0.6325 &  0.0013 & 0.4958 \\
\(\phi_3\)     & 10.0000 & -0.0243 & 0.3705 &  0.0036 & 0.4701 &  0.0121 & 0.3230 \\
\(S_0\)       & 1.0000  & -0.0009 & 0.0355 & -0.0018 & 0.0390 &  0.0002 & 0.0331 \\
\(M_c\)       & 5.7143  & -0.0056 & 0.3896 & -0.0063 & 0.4203 &  0.0088 & 0.3468 \\
\(\mu_0\)     & 1.0000  & -0.0008 & 0.0710 & -0.0025 & 0.0776 &  0.0011 & 0.0659 \\
\(\phi_0\)    & 5.7143  & -0.0058 & 0.2268 & -0.0022 & 0.2417 &  0.0036 & 0.1892 \\
\midrule
\multicolumn{8}{l}{\textit{Panel B: Stage II zero-regime identification}} \\
\multicolumn{2}{l}{Mean \(\widehat s\)}
& \multicolumn{2}{c}{0.6658}
& \multicolumn{2}{c}{0.6645}
& \multicolumn{2}{c}{0.6653} \\
\multicolumn{2}{l}{Mean \(\widehat\rho\)}
& \multicolumn{2}{c}{0.6657}
& \multicolumn{2}{c}{0.4665}
& \multicolumn{2}{c}{0.8326} \\
\multicolumn{2}{l}{Mean \((\widehat\rho-\widehat s)\)}
& \multicolumn{2}{c}{\(-0.0000\)}
& \multicolumn{2}{c}{\(-0.1981\)}
& \multicolumn{2}{c}{0.1673} \\
\multicolumn{2}{l}{Classification rate}
& \multicolumn{2}{c}{81.5\%}
& \multicolumn{2}{c}{100\%}
& \multicolumn{2}{c}{100\%} \\
\bottomrule
\end{tabular}

\vspace{2mm}
\begin{minipage}{0.95\textwidth}
\footnotesize
\textit{Notes:} Bias and RMSE in Panel A are calculated across 200 Monte Carlo replications for each regime. The quantities in Panel B are replication averages. All Stage I and Stage II estimations converged successfully. No additional restricted-model fitting was triggered under this scenario. Classification rates are based on the numerical tolerance specified in Section~\ref{subsec:simulation_design}.
\end{minipage}
\end{table}

\subsection{Experiment 2: No-Common-Shock Scenario}
\label{subsec:simulation_no_shock}

In the second experiment, the true common-shock intensity is set to \(\lambda_0=0\). As in Experiment 1, three observation regimes are considered: ordinary, zero-inflated, and zero-deflated sampling. This experiment evaluates the ability of the proposed procedure to identify near-boundary common-shock estimates, select the restricted no-common-shock specification, and subsequently distinguish among the zero-affected observation regimes.

Table~\ref{tab:simulation_no_shock} presents the Monte Carlo results. Panel A summarises the Stage I parameter recovery results based on the specification selected following common-shock assessment. The estimated power parameter exhibits small biases and RMSEs across all three regimes, with Monte Carlo biases of $0.0000$, $-0.0015$, and $-0.0003$, respectively. The idiosyncratic dispersion parameters are also recovered accurately, with relatively small biases and RMSEs.

The initial positive common-shock GMM estimation yields average estimates of $\lambda_0$ of $0.00425$, $0.00435$, and $0.00387$ under ordinary, zero-inflated, and zero-deflated sampling, respectively. All 600 replications trigger the prescribed numerical screening criteria, leading to additional estimation of the restricted no-common-shock specification. Based on comparisons of the GMM objective values, the restricted specification is selected in $94.0\%$, $91.5\%$, and $95.0\%$ of the replications, respectively, while the remaining replications retain the positive common-shock specification. Following model assessment, the average estimated common-shock intensities remain close to zero across all three regimes.

Panel B reports the Stage II results based on the selected Stage I specification. Under ordinary sampling, the fitted intrinsic and observation-level nonzero probabilities are close, with a Monte Carlo average probability gap of \(0.0013\). Under zero inflation and zero deflation, the corresponding average gaps are \(-0.1534\) and \(0.2379\), respectively, consistent with the expected directions of zero modification. The descriptive classification rates are \(91.0\%\), \(100\%\), and \(100\%\) for the ordinary, zero-inflated, and zero-deflated regimes, respectively.

Overall, Experiment 2 demonstrates that the common-shock assessment procedure selects the restricted specification in most replications when the true common-shock intensity is zero. The subsequent Stage II estimation also effectively distinguishes among the three zero-affected observation regimes, supporting the applicability of the proposed two-stage framework in the absence of common-shock dependence.

\begin{table}[htbp]
\centering
\caption{Monte Carlo results for the no-common-shock
scenario (\(\lambda_0=0\), \(R=200\)).}
\label{tab:simulation_no_shock}
\small
\begin{tabular}{lrrrrrrr}
\toprule
& & \multicolumn{2}{c}{Ordinary}
  & \multicolumn{2}{c}{Zero-inflated}
  & \multicolumn{2}{c}{Zero-deflated} \\
\cmidrule(lr){3-4}
\cmidrule(lr){5-6}
\cmidrule(lr){7-8}
Parameter & True
& Bias & RMSE
& Bias & RMSE
& Bias & RMSE \\
\midrule
\multicolumn{8}{l}{\textit{Panel A: Stage I parameter recovery}} \\
\(p\)          & 1.5000  &  0.0000 & 0.0117 & -0.0015 & 0.0134 & -0.0003 & 0.0081 \\
\(\lambda_0\)  & 0.0000  &  0.0002 & 0.0015 &  0.0003 & 0.0015 &  0.0001 & 0.0007 \\
\(\phi_1\)     & 12.0000 &  0.0265 & 0.3521 &  0.0675 & 0.3975 &  0.0070 & 0.2511 \\
\(\phi_2\)     & 14.0000 &  0.0293 & 0.3420 &  0.0751 & 0.4269 &  0.0002 & 0.2906 \\
\(\phi_3\)     & 10.0000 &  0.0415 & 0.2735 &  0.0584 & 0.3692 &  0.0114 & 0.2146 \\
\midrule
\multicolumn{8}{l}{\textit{Panel B: Stage II zero-regime identification}} \\
\multicolumn{2}{l}{Mean \(\widehat s\)}
& \multicolumn{2}{c}{0.5245}
& \multicolumn{2}{c}{0.5214}
& \multicolumn{2}{c}{0.5248} \\
\multicolumn{2}{l}{Mean \(\widehat\rho\)}
& \multicolumn{2}{c}{0.5258}
& \multicolumn{2}{c}{0.3680}
& \multicolumn{2}{c}{0.7627} \\
\multicolumn{2}{l}{Mean \((\widehat\rho-\widehat s)\)}
& \multicolumn{2}{c}{0.0013}
& \multicolumn{2}{c}{\(-0.1534\)}
& \multicolumn{2}{c}{0.2379} \\
\multicolumn{2}{l}{Classification rate}
& \multicolumn{2}{c}{91.0\%}
& \multicolumn{2}{c}{100\%}
& \multicolumn{2}{c}{100\%} \\
\bottomrule
\end{tabular}

\vspace{2mm}
\begin{minipage}{0.95\textwidth}
\footnotesize
\textit{Notes:} Bias and RMSE in Panel A are calculated across 200 Monte Carlo replications per regime. The quantities in Panel B are replication averages. All estimations converged successfully.
Both panels use the Stage I specification selected after common-shock assessment, rather than imposing the true common-shock status. When the restricted model is selected, \(\widehat\lambda_0=0\) is imposed. Classification rates are based on the numerical tolerance specified in
Section~\ref{subsec:simulation_design}.
\end{minipage}
\end{table}

\section{Empirical Application}
\label{sec:application}

\subsection{Data Construction and Observation Regime}
\label{subsec:data_description}

The empirical application is based on a health-insurance claims portfolio from a Chinese health fund. The dataset contains claim records together with policyholder characteristics and underwriting variables, including age at issuance, gender, smoking status, insurance level, health loading, claim type, reporting date and geographical region. Claims are classified into three categories: disease, accident and other.

For each aggregate claim record \(i\), we construct a trivariate response vector
\[
\mathbf Z_i
=
(Z_{i1},Z_{i2},Z_{i3})^\top
=
\left(
Z_{i,\mathrm{disease}},
Z_{i,\mathrm{accident}},
Z_{i,\mathrm{other}}
\right)^\top,
\]
where each component represents the aggregate claim amount associated with the corresponding claim category. When an aggregate record contains multiple claim-detail rows, the amounts are allocated to their respective claim categories and summed within the record. This reconstruction produces one trivariate response vector for each aggregate claim record.

The explanatory variables include age at issuance, gender, smoking status, insurance level, health loading and geographical region. Categorical variables are represented by binary indicators, while regional information is grouped into broader macro-regions and encoded using dummy variables. Continuous covariates are standardised using the training-sample statistics.

The initial aggregation yields 40,030 records, of which 11 are excluded due to missing or invalid reporting dates. The remaining 40,019 observations are ordered chronologically by reporting date and divided into training and testing samples using an 80/20 split, resulting in 32,015 training observations and 8,004 testing observations.

An important feature of the reconstructed dataset is that every observed aggregate record contains at least one positive claim component. Consequently,
\[
Z_{i,\mathrm{disease}}
+
Z_{i,\mathrm{accident}}
+
Z_{i,\mathrm{other}}
>0
\]
for every observed record \(i\). Although individual claim categories may have zero amounts, the full trivariate response vector never equals the all-zero vector.  We therefore interpret the claim-based recording mechanism as Type~I zero
truncation and model the observed response as:
\[
\mathbf Z_i
\overset{d}{=}
\mathbf W_i
\mid
\mathbf W_i\neq\mathbf 0,
\]
where \(\mathbf W_i\) denotes the latent untruncated multivariate Tweedie claim vector.

Table~\ref{tab:claim_descriptive} summarises the marginal characteristics of the reconstructed claims data.

\begin{table}[htbp]
\centering
\caption{Descriptive statistics of the reconstructed claim amounts.}
\label{tab:claim_descriptive}
\small
\begin{tabular}{lrrrr}
\hline
Margin & Mean & Variance & Zero rate & Skewness \\
\hline
Disease
& 5854.23 & $1.305\times10^{8}$ & 0.0957 & 9.95 \\
Accident
& 356.54 & $7.027\times10^{6}$ & 0.9484 & 13.37 \\
Other
& 484.08 & $1.240\times10^{7}$ & 0.9353 & 15.83 \\
Total
& 6694.85 & $1.462\times10^{8}$ & 0.0000 & 9.15 \\
\hline
\end{tabular}
\end{table}

As shown in Table~\ref{tab:claim_descriptive}, disease claims account for the largest share of aggregate claim amounts, whereas accident and other claims exhibit high marginal zero frequencies. All three categories are strongly right-skewed and highly dispersed, consistent with the semi-continuous characteristics motivating Tweedie modelling. These features, together with the Type~I zero-truncated observation structure, motivate the conditional GMM estimation applied in the following subsection.


\subsection{Model Estimation and Comparison}
\label{subsec:model_estimation}

\subsubsection{Model Estimation and Common-Shock Assessment}
\label{subsubsec:model_estimation}

We estimate the proposed ZAMTw model using the conditional GMM procedure developed in Section~\ref{sec:inference}. The estimation is based on 32,015 training observations and a regression design containing 12 covariates, including the intercept. We employ 87 selected instrumented moment conditions, comprising 36 first-moment conditions, 36 marginal-zero conditions, six second-moment conditions, three cross-moment conditions and six pairwise-zero conditions. A fixed diagonal weighting matrix is used to standardise the moment conditions, and multiple starting values are considered to assess numerical stability.

We initially fit both the positive-common-shock and restricted no-common-shock specifications of the ZAMTw model. The positive-common-shock fit yields an estimated intensity of $\widehat\lambda_0=0.000639$, indicating proximity to the zero boundary. Under the restriction $S_0=M_c=\lambda_0=0$, the remaining parameters are re-estimated using the same conditional GMM procedure. Although the positive-common-shock specification achieves a lower GMM objective (0.008518 versus 0.009677), the restricted specification is selected based on the prescribed numerical assessment and its greater parsimony. We therefore adopt the no-common-shock ZAMTw specification for the subsequent empirical analysis.

Under the selected specification, the estimated power parameter is $\widehat p=1.5077$, and the average intrinsic nonzero probability is $\overline{\widehat s}=0.2047$. Thus, the fitted latent Tweedie process assigns substantial probability to the all-zero state, although such observations are absent from the original trivariate claims sample. Since the observed data follow Type I zero truncation, the observation-level nonzero probability satisfies $\rho_i=1$, and no separate Bernoulli estimation is required.

\subsubsection{Model Comparison}
\label{subsubsec:model_comparison}

To evaluate the empirical fitting performance of the proposed ZAMTw framework, we compare the selected no-common-shock specification with ordinary Tweedie regression fitted directly to the observed claims. Both models use the same training sample and regression covariates, with the power parameter fixed at $\widehat p=1.5077$. The comparison is based on the log-likelihood, Akaike information criterion (AIC), corrected AIC (AICc), and Bayesian information criterion (BIC).

Table~\ref{tab:zamtw_model_comparison} presents the comparison results. The ZAMTw specification achieves a higher log-likelihood than ordinary Tweedie regression, together with substantially lower AIC, AICc and BIC values. These findings indicate that the proposed ZAMTw framework provides a better likelihood-based fit to the observed claims data under the present comparison. In particular, explicitly accounting for the Type I zero-truncation mechanism improves the representation of the observed claim distribution.

\begin{table}[htbp]
\centering
\caption{Likelihood-based comparison of ordinary Tweedie regression and the ZAMTw model.}
\label{tab:zamtw_model_comparison}
\small
\begin{tabular}{lcc}
\toprule
Criterion
& Ordinary Tweedie
& ZAMTw \\
\midrule
Power parameter $p$
& 1.5077 & 1.5077 \\
Log-likelihood
& -347308.9538 & -336516.3563 \\
AIC
& 694695.9076 & 673110.7126 \\
BIC
& 695022.4920 & 673437.2971 \\
AICc
& 694696.0052 & 673110.8102 \\
Number of fitted parameters
& 39 & 39 \\
\bottomrule
\end{tabular}

\vspace{2mm}
\begin{minipage}{0.95\textwidth}
\footnotesize
\textit{Notes:} Results are based on the 32,015 training observations. Both models use the common power parameter $\widehat p=1.5077$ obtained from the conditional GMM estimation. Ordinary Tweedie regression ignores the observation-level truncation mechanism, whereas ZAMTw explicitly conditions on the non-all-zero event.
\end{minipage}
\end{table}

\subsection{Latent Mean Reconstruction and Predictive Assessment}
\label{subsec:model_assessment}

We assess the predictive performance of the proposed ZAMTw framework against ordinary Tweedie GLMs fitted directly to the observed claims. Both approaches use the same chronological training and testing samples, regression covariates, and Tweedie power parameter. Table~\ref{tab:latent_prediction} reports the out-of-sample point predictions together with the latent means reconstructed under ZAMTw.

\begin{table}[htbp]
\centering
\caption{Latent mean reconstruction and out-of-sample predictive performance.}
\label{tab:latent_prediction}
\small
\begin{tabular}{lrrrrrrrr}
\hline
& & & \multicolumn{2}{c}{Predicted mean}
& \multicolumn{2}{c}{WAPE}
& \multicolumn{2}{c}{RMSE} \\
\cline{4-5}\cline{6-7}\cline{8-9}
Margin & Observed & Latent
& Ordinary & ZAMTw
& Ordinary & ZAMTw
& Ordinary & ZAMTw \\
\hline
Disease
& 5044.22 & 1349.60
& 6048.18 & 6135.45
& 0.9377 & 0.9462
& 8661.34 & 8675.20 \\
Accident
& 370.27 & 74.91
& 363.87 & 319.34
& 1.8653 & 1.7558
& 2593.37 & 2597.01 \\
Other
& 475.78 & 107.26
& 491.29 & 453.10
& 1.8768 & 1.7957
& 3613.15 & 3619.90 \\
\hline
\end{tabular}
\vspace{0.1in}

\begin{minipage}{0.95\textwidth}
\footnotesize
\textit{Notes:} All results are evaluated on the testing sample. Latent means are reconstructed from the selected no-common-shock ZAMTw specification estimated by conditional GMM. ZAMTw predicted means incorporate the Type I zero-truncation adjustment. Ordinary Tweedie GLMs are fitted directly to the observed claims using the same fixed power parameter. WAPE denotes weighted absolute percentage error, calculated as the sum of absolute prediction errors divided by the total observed claim amount, and RMSE denotes root mean squared error.
\end{minipage}
\end{table}

For point prediction, weighted absolute percentage error (WAPE) is defined as
\[
\operatorname{WAPE}_j
=
\frac{
\sum_{i\in\mathcal I_{\mathrm{test}}}
|Z_{ij}-\widehat Z_{ij}|
}{
\sum_{i\in\mathcal I_{\mathrm{test}}}
|Z_{ij}|
}.
\]
Compared with ordinary Tweedie regression, ZAMTw achieves lower WAPE for accident and other claims, with relative reductions of \(5.87\%\) and \(4.32\%\), respectively. Although ordinary Tweedie yields a slightly lower WAPE for disease claims, the two models exhibit broadly comparable root mean squared errors (RMSE) across all three margins. The relatively weaker predictive performance for disease claims may be associated with their high variability and heavy-tailed distribution, which make individual claim amounts more difficult to predict accurately. Moreover, RMSE places greater weight on large prediction errors, making it particularly sensitive to extreme claim amounts.

Beyond point prediction, ZAMTw provides model-based reconstruction of the latent untruncated claim means. Under Type I zero truncation, the fitted conditional mean satisfies
\[
\widehat{E}(Z_{ij}\mid\boldsymbol x_i)
=
\frac{\widehat\nu_{ij}}{\widehat s_i},
\]
where \(\widehat\nu_{ij}\) is the estimated latent mean and \(\widehat s_i\) is the fitted intrinsic nonzero probability of the trivariate Tweedie vector. As shown in Table~\ref{tab:latent_prediction}, the reconstructed latent means are substantially smaller than the observed claim means across all three margins. This distinction illustrates the effect of Type I zero truncation and provides model-based information about the underlying untruncated claim-generating process.

Beyond claim amount prediction, we assess whether explicitly accounting for Type I zero truncation improves marginal zero-probability prediction. Although all-zero claim vectors are excluded from the observed sample, individual margins may still be zero. Under the selected no-common-shock ZAMTw specification, the conditional zero probability for margin \(j\) is
\[
\Pr(Z_{ij}=0\mid\boldsymbol x_i)
=
\frac{\exp(-\lambda_{ij})-\exp(-\Lambda_i)}{1-\exp(-\Lambda_i)},
\qquad
\Lambda_i=\sum_{k=1}^{3}\lambda_{ik}.
\]
In contrast, ordinary Tweedie regression uses the zero probability implied by its fitted untruncated marginal distribution. To evaluate these predictions, let \(V_{ij}=\mathbf{1}\{Z_{ij}=0\}\) and \(\widehat q_{ij}=\widehat{\Pr}(Z_{ij}=0\mid\boldsymbol x_i)\). The Brier score (BS) and binary log loss (BLL) are defined as
\[
\begin{aligned}
\operatorname{BS}_j
&=
\frac{1}{n_{\mathrm{test}}}
\sum_{i\in\mathcal I_{\mathrm{test}}}
(V_{ij}-\widehat q_{ij})^2,\\
\operatorname{BLL}_j
&=
-\frac{1}{n_{\mathrm{test}}}
\sum_{i\in\mathcal I_{\mathrm{test}}}
\left[
V_{ij}\log\widehat q_{ij}
+(1-V_{ij})\log(1-\widehat q_{ij})
\right].
\end{aligned}
\]
Both are proper scoring rules, with lower values indicating better probabilistic predictions. Table~\ref{tab:zero_prediction} reports the testing-sample results.

\begin{table}[htbp]
\centering
\caption{Out-of-sample marginal zero-probability prediction.}
\label{tab:zero_prediction}
\small
\begin{tabular}{lrrrrrrr}
\hline
& \multicolumn{3}{c}{Zero probability}
& \multicolumn{2}{c}{Brier score}
& \multicolumn{2}{c}{Binary log loss} \\
\cline{2-4}\cline{5-6}\cline{7-8}
Margin
& Observed & Ordinary & ZAMTw
& Ordinary & ZAMTw
& Ordinary & ZAMTw \\
\hline
Disease
& 0.1134 & 0.5436 & 0.0929
& 0.2894 & 0.0998
& 0.7732 & 0.3494 \\
Accident
& 0.9453 & 0.9647 & 0.9476
& 0.0520 & 0.0515
& 0.2154 & 0.2102 \\
Other
& 0.9369 & 0.9604 & 0.9365
& 0.0592 & 0.0585
& 0.2367 & 0.2295 \\
\hline
\end{tabular}
\vspace{0.1in}

\begin{minipage}{0.95\textwidth}
\footnotesize
\textit{Notes:} Observed zero probabilities are empirical marginal zero frequencies in the testing sample, while predicted zero probabilities are averaged over testing observations. Brier scores and binary log losses are calculated using observation-level predicted probabilities.
\end{minipage}
\end{table}

Table~\ref{tab:zero_prediction} shows that ZAMTw achieves lower Brier scores and binary log losses across all three margins, with the largest improvement for disease claims. For this margin, ordinary Tweedie predicts a zero frequency of \(0.5436\), substantially exceeding the observed frequency of \(0.1134\), whereas ZAMTw predicts \(0.0929\). The corresponding Brier score and binary log loss decrease by \(65.53\%\) and \(54.81\%\), respectively. These findings provide evidence that accounting for multivariate zero truncation improves the prediction of marginal zero events.

Overall, the empirical results demonstrate that ZAMTw enables model-based reconstruction of latent claim means, improves out-of-sample marginal zero-probability prediction, and provides competitive claim amount predictions, with lower WAPE for accident and other claims.


\subsection{Dimensional Projection and Regime Consistency}
\label{subsec:dimensional_projection}

\subsubsection{Dimensional Projection and Zero Patterns}
\label{subsubsec:projection_zero_patterns}

To further examine the applicability of the proposed ZAMTw framework across different observation regimes, we consider dimensional projections of the original trivariate claims data. While the full trivariate sample follows a Type I zero-truncated observation scheme, removing one response margin may produce all-zero observations in the remaining two-dimensional vector.

Starting from the original trivariate response
\[
\mathbf Z_i
=
(Z_{i,\mathrm{disease}},
Z_{i,\mathrm{accident}},
Z_{i,\mathrm{other}})^\top,
\]
we construct three bivariate projections:
\begin{equation*}
\mathbf Z_i^{(DA)}
=
(Z_{i,\mathrm{disease}},
Z_{i,\mathrm{accident}})^\top,\quad
\mathbf Z_i^{(DO)}
=
(Z_{i,\mathrm{disease}},
Z_{i,\mathrm{other}})^\top,\quad
\mathbf Z_i^{(AO)}
=
(Z_{i,\mathrm{accident}},
Z_{i,\mathrm{other}})^\top.
\end{equation*}

The original observations and chronological training--testing split are preserved throughout the projection. In particular, observations that become all-zero after removing a margin are retained rather than discarded. This allows the projected samples to be examined under the zero-retained observation setting of the unified framework.
Table~\ref{tab:projection_zero_patterns} reports the all-zero counts and corresponding rates for each bivariate projection. All three bivariate projections contain all-zero observations, despite the absence of all-zero vectors in the original trivariate sample. The projected all-zero rates differ substantially across the three combinations.

\begin{table}[!ht]
\centering
\caption{All-zero patterns under bivariate projections.}
\label{tab:projection_zero_patterns}
\small
\begin{tabular}{llrrr}
\hline
Sample
& Projection
& $n$
& All-zero count
& All-zero rate \\
\hline
Training
& Disease--Accident
& 32015 & 1549 & 0.04838 \\
& Disease--Other
& 32015 & 1339 & 0.04182 \\
& Accident--Other
& 32015 & 28352 & 0.88559 \\
\hline
Testing
& Disease--Accident
& 8004 & 478 & 0.05972 \\
& Disease--Other
& 8004 & 428 & 0.05347 \\
& Accident--Other
& 8004 & 7063 & 0.88243 \\
\hline
Combined
& Disease--Accident
& 40019 & 2027 & 0.05065 \\
& Disease--Other
& 40019 & 1767 & 0.04415 \\
& Accident--Other
& 40019 & 35415 & 0.88495 \\
\hline
\end{tabular}
\end{table}

For the Disease--Accident and Disease--Other projections, the combined all-zero rates are approximately $5.07\%$ and $4.42\%$, respectively. In contrast, the Accident--Other projection exhibits a substantially higher all-zero rate of approximately $88.50\%$. This difference reflects the predominance of disease claims in the original portfolio, such that removing the disease margin leaves a large proportion of observations with no claims in either remaining category.

The projected zero patterns are broadly consistent between the training and testing samples, particularly for the Accident--Other projection. These results illustrate how dimensional projection changes the observed zero structure and motivate the examination of the corresponding zero-affected regimes in the following subsection.

\subsubsection{Identification of the Projected Zero Mechanism}
\label{subsubsec:projected_zero_mechanism}

We first derive the zero mechanism induced by dimensional projection of the original trivariate Type I zero-truncated distribution, and then examine whether independent two-stage estimation identifies the theoretically implied regime.

\paragraph{Zero mechanism induced by dimensional projection.}

Consider a bivariate projection retaining margins
$j$ and $k$, and let
\[
\mathbf W_i^{(jk)}
=
(W_{ij},W_{ik})^\top
\]
denote the corresponding latent Tweedie vector. Define its intrinsic nonzero probability as
\[
s_i^{(jk)}
=
\Pr\left(
\mathbf W_i^{(jk)}\neq\mathbf 0
\mid\boldsymbol x_i
\right),
\]
and let
\[
s_i^{(3)}
=
\Pr\left(
\mathbf W_i\neq\mathbf 0
\mid\boldsymbol x_i
\right)
\]
denote the intrinsic nonzero probability of the original trivariate latent vector.

Since the observed data are selected under the original trivariate Type I zero-truncation mechanism, the observed nonzero probability of the bivariate projection satisfies
\[
\begin{aligned}
\rho_i^{(jk)}
&=
\Pr\left(
\mathbf Z_i^{(jk)}\neq\mathbf 0
\mid\boldsymbol x_i
\right)
=
\Pr\left(
\mathbf W_i^{(jk)}\neq\mathbf 0
\mid
\mathbf W_i\neq\mathbf 0,
\boldsymbol x_i
\right)
=
\frac{s_i^{(jk)}}{s_i^{(3)}}.
\end{aligned}
\]

Under the nondegenerate Tweedie specification,
\[
0<s_i^{(jk)}<s_i^{(3)}<1,
\]
and hence
\[
s_i^{(jk)}
<
\rho_i^{(jk)}
<
1.
\]

According to the zero-affected construction in Section~\ref{sec:framework}, this relationship corresponds to a zero-deflated retained distribution. Its implied zero-deflation parameter is
\[
\delta_i^{(jk)}
=
\frac{
\rho_i^{(jk)}-s_i^{(jk)}
}{
1-s_i^{(jk)}
}.
\]

Thus, although the original trivariate sample is Type I zero truncated, its bivariate projections exhibit zero-deflated observation mechanisms relative to their latent bivariate distributions. This relationship follows from the original sampling condition and dimensional projection, rather than from introducing an additional zero-modification process.

\paragraph{Independent bivariate estimation and regime identification.}

To examine the applicability of the proposed procedure under zero-retained sampling, we independently apply the two-stage estimation algorithm in Section~\ref{sec:inference} to each of the three bivariate projections.

In Stage I, the latent parameters are estimated independently for each projection using its
non-all-zero subsample, rather than inherited from the original trivariate model. Both positive and restricted no-common-shock specifications are considered under the conditional GMM framework.

The positive-common-shock specifications achieve lower overall GMM objectives but exhibit considerable numerical sensitivity, including very small fitted intrinsic nonzero probabilities, large dispersion estimates and substantially higher Jacobian condition numbers. In contrast, the restricted specifications produce more stable parameter estimates across multiple starting values. Considering these numerical diagnostics and model parsimony, we therefore adopt the no-common-shock specification for all three bivariate projections, imposing
\[
\widehat S_0^{(jk)}
=
\widehat M_c^{(jk)}
=
\widehat\lambda_0^{(jk)}
=
0.
\]
This selection is based on numerical stability and parsimony rather than a formal statistical test of common-shock dependence.

Under the selected specifications, the intrinsic nonzero probabilities are calculated as
\[
\widehat s_i^{(jk)}
=
1-\exp\left[
-\left(
\widehat\lambda_{ij}^{(jk)}
+
\widehat\lambda_{ik}^{(jk)}
\right)
\right],
\]
where the fitted Poisson intensities are obtained from the independently estimated bivariate Tweedie parameters.

In Stage II, we use the full zero-retained sample of each projection, including its all-zero observations, to estimate the observation-level nonzero probability. Define
\[
R_i^{(jk)}
=
\mathbf 1\{
\mathbf Z_i^{(jk)}\neq\mathbf 0
\}.
\]
Following Section~\ref{sec:inference}, we fit a Bernoulli regression:
\[
\rho_i^{(jk)}
=
\operatorname{logit}^{-1}
\left(
\boldsymbol x_i^\top
\boldsymbol\gamma^{(jk)}
\right).
\]

The fitted probabilities $\widehat\rho_i^{(jk)}$ are compared with the intrinsic probabilities $\widehat s_i^{(jk)}$ to classify the observation-level zero regime, using a numerical
tolerance of $10^{-6}$. For observations satisfying $\widehat\rho_i^{(jk)}>\widehat s_i^{(jk)}$, the corresponding zero-deflation parameter is estimated by
\[
\widehat\delta_i^{(jk)}
=
\frac{
\widehat\rho_i^{(jk)}
-
\widehat s_i^{(jk)}
}{
1-\widehat s_i^{(jk)}
}.
\]

Table~\ref{tab:bivariate_regime_results} summarises the independent two-stage estimates and zero-regime classification results for the training sample. The fitted zero regimes are predominantly consistent with the theoretical zero-deflation relationship. All training observations in the Disease--Accident and Disease--Other projections are classified as zero-deflated, compared with 93.61\% in the Accident--Other projection. The latter discrepancy may partly reflect its much smaller non-all-zero Stage I sample of 3,663 observations, compared with more than 30,000 in each of the other two projections.

\begin{table}[!ht]
\centering
\caption{Independent bivariate two-stage estimation and zero-regime identification (training sample).}
\label{tab:bivariate_regime_results}
\small
\begin{tabular}{lrrrrr}
\hline
Projection
& $\widehat p$
& Mean $\widehat s$
& Mean $\widehat\rho$
& Mean $\widehat\delta$
& Deflated proportion \\
\hline
Disease--Accident
& 1.5864 & 0.1442 & 0.9516 & 0.9431 & 1.0000 \\
Disease--Other
& 1.6166 & 0.2440 & 0.9582 & 0.9440 & 1.0000 \\
Accident--Other
& 1.6300 & 0.0605 & 0.1144 & 0.0621 & 0.9361 \\
\hline
\end{tabular}
\vspace{0.1in}

\begin{minipage}{0.95\textwidth}
\footnotesize
\textit{Notes:} All three projections use independently estimated no-common-shock latent Tweedie models. Observed nonzero probabilities are estimated through projection-specific Bernoulli regressions. Mean $\widehat\delta$ is calculated over observations classified as zero-deflated. Deflated proportion denotes the fraction of observations satisfying $\widehat\rho_i^{(jk)}>\widehat s_i^{(jk)}$.
\end{minipage}
\end{table}

The small proportion of fitted zero-inflated observations in the Accident--Other projection does not contradict the theoretical projection relationship, which is defined relative to the true latent distribution. Rather, it indicates that the independently estimated bivariate latent and observation-level probabilities do not satisfy the theoretical restriction uniformly. Overall, the predominant zero-deflated classifications are consistent with the observation mechanism induced by dimensional projection.

\paragraph{Out-of-sample zero-probability calibration.}

We further assess the observation-level nonzero probabilities using the testing sample. Table~ \ref{tab:bivariate_zero_calibration} compares the empirical nonzero frequencies with the probabilities predicted by the independently fitted Stage II Bernoulli models. The proportion of testing observations classified as zero-deflated is also reported.

\begin{table}[!ht]
\centering
\caption{Out-of-sample zero-probability calibration and regime consistency under bivariate projection.}
\label{tab:bivariate_zero_calibration}
\small
\begin{tabular}{lrrr}
\hline
Projection
& Empirical $\rho$
& Fitted $\widehat\rho$
& Deflated proportion \\
\hline
Disease--Accident
& 0.94028 & 0.95096 & 1.0000 \\
Disease--Other
& 0.94653 & 0.95709 & 1.0000 \\
Accident--Other
& 0.11757 & 0.11675 & 0.9440 \\
\hline
\end{tabular}
\vspace{0.1in}

\begin{minipage}{0.95\textwidth}
\footnotesize
\textit{Notes:} Fitted nonzero probabilities are obtained from the Stage II Bernoulli models estimated using the training samples. Deflated proportions are evaluated by comparing these probabilities with the independently estimated Stage I intrinsic nonzero probabilities on the testing sample.
\end{minipage}
\end{table}

The fitted nonzero probabilities are reasonably close to the empirical testing frequencies. 
The estimated regime classifications are also broadly stable across the training and testing samples. Overall, the dimensional projection analysis demonstrates the practical applicability of the proposed two-stage estimation procedure to zero-retained bivariate claims data with substantially different zero frequencies. The independently estimated models predominantly identify zero-deflated regimes, consistent with the theoretical implications of the original trivariate Type I truncation mechanism.

\section{Concluding Remarks}
\label{sec:discussion}

This paper develops the unified ZAMTw framework accommodating ordinary, zero-inflated, zero-deflated and Type I zero-truncated distributions under common-shock dependence. By separating the latent multivariate Tweedie process from the observation-level zero mechanism through a common nonzero-core representation, the framework allows different observation regimes to be analysed using a unified two-stage estimation procedure. Stage I estimates the latent parameters and common-shock dependence through conditional GMM, while Stage II identifies the observation-level zero mechanism by comparing observed and intrinsic nonzero probabilities.

The simulation studies demonstrate accurate latent parameter recovery and effective zero-regime identification under both positive and no-common-shock scenarios. When the common-shock component is absent, the numerical boundary assessment selects the restricted specification in most replications. Classification accuracy is generally high, although identifying the ordinary regime is more sensitive to sampling variability and the classification tolerance when the observed and intrinsic nonzero probabilities are close.

In the empirical application, the original trivariate health-insurance claims data follow a Type I zero-truncated observation structure, and the analysis favours a parsimonious no-common-shock specification. Compared with ordinary Tweedie regression, the proposed model achieves a better likelihood-based fit and improves out-of-sample marginal zero-probability predictions across all three claim categories, particularly for disease claims. It also achieves lower WAPE for accident and other claims while maintaining broadly comparable RMSE across all three margins. Furthermore, the truncation-adjusted estimation enables model-based reconstruction of latent untruncated claim means, which are substantially smaller than the observed conditional means. These findings highlight the importance of accounting for the observation-level zero mechanism in both predictive modelling and the reconstruction of underlying insurance risk characteristics.

The dimensional projection analysis provides further evidence of the framework's applicability across observation regimes. Although the original trivariate sample contains no all-zero observations, its bivariate projections exhibit substantially different zero frequencies. Theoretically, dimensional projection of a Type I zero-truncated multivariate Tweedie distribution induces a zero-deflated retained distribution. Independent two-stage estimation predominantly identifies these zero-deflated regimes, with well-calibrated observed nonzero probabilities and broadly stable classifications across training and testing samples, including for projections with relatively small non-all-zero samples.

Several directions remain for future research. First, the current dependence construction relies on a single common shock and induces nonnegative latent cross-covariances. Extensions to multiple common shocks or more flexible dependence structures would broaden its applicability to insurance portfolios with more complex dependence patterns. Second, the proposed estimation procedure uses a one-step conditional GMM estimator with a fixed diagonal weighting matrix. Further research could investigate more efficient weighting schemes and alternative moment conditions to improve estimation efficiency and numerical stability. Third, the current assessment of common-shock dependence relies on numerical diagnostics and comparisons of GMM objectives rather than formal statistical hypothesis testing. Future research could develop hypothesis testing procedures for the presence of common-shock dependence, particularly when the common-shock parameters lie near the boundary of the parameter space.

From an actuarial perspective, distinguishing the latent claim-generating process from the observation-level zero mechanism is particularly relevant when claims data are subject to different recording, selection or aggregation mechanisms. The proposed framework offers a coherent approach to analysing multivariate claim distributions under these settings, with potential applications in risk assessment, insurance pricing and portfolio management.

\appendix

\section{Derivation of Latent Moments}
\label{app:latent_moments}

Recall that
\[
W_{ij}=a_jY_{i0}+Y_{ij},
\qquad
a_j=\left(\frac{\mu_0}{\mu_j^\star}\right)^{1-p},
\]
where the underlying Tweedie components are mutually independent.
Using $S_0=\mu_0^{2-p}$ and $M_c=\phi_0\mu_0^{2-p}$, we obtain
\[
a_j\mu_0
=S_0(\mu_j^\star)^{p-1},
\qquad
a_j^2\phi_0\mu_0^p
=M_c(\mu_j^\star)^{2p-2},
\]
and, for $j\neq k$,
\[
a_ja_k\phi_0\mu_0^p
=M_c(\mu_j^\star)^{p-1}
(\mu_k^\star)^{p-1}.
\]

By linearity of expectation and independence,
\begin{align*}
\nu_{ij}
&:=E(W_{ij}\mid\boldsymbol x_i) =a_j\mu_0+\mu_{ij}
=\mu_{ij}+S_0(\mu_j^\star)^{p-1},\\
V_{ij}
&:=\operatorname{Var}(W_{ij}\mid\boldsymbol x_i)=a_j^2\phi_0\mu_0^p+\phi_j\mu_{ij}^p=M_c(\mu_j^\star)^{2p-2}
+\phi_j\mu_{ij}^p,\\
C_{ijk}
&:=\operatorname{Cov}(W_{ij},W_{ik}\mid\boldsymbol x_i) =a_ja_k\phi_0\mu_0^p =M_c(\mu_j^\star)^{p-1}
(\mu_k^\star)^{p-1},
\qquad j\neq k.
\end{align*}

Finally, by the definition of conditional variance,
\begin{align*}
\operatorname{Var}(W_{ij}\mid\boldsymbol x_i)
&=
E(W_{ij}^2\mid\boldsymbol x_i)
-
\left[E(W_{ij}\mid\boldsymbol x_i)\right]^2.
\end{align*}
Rearranging gives
\begin{align*}
E(W_{ij}^2\mid\boldsymbol x_i)
&=
\operatorname{Var}(W_{ij}\mid\boldsymbol x_i)
+
\left[E(W_{ij}\mid\boldsymbol x_i)\right]^2=V_{ij}+\nu_{ij}^2.
\end{align*}

Similarly, for $j\neq k$, the definition of conditional covariance gives
\begin{align*}
\operatorname{Cov}(W_{ij},W_{ik}\mid\boldsymbol x_i)
&=
E(W_{ij}W_{ik}\mid\boldsymbol x_i)
-
E(W_{ij}\mid\boldsymbol x_i)
E(W_{ik}\mid\boldsymbol x_i).
\end{align*}
Hence,
\begin{align*}
E(W_{ij}W_{ik}\mid\boldsymbol x_i)
&=
\operatorname{Cov}(W_{ij},W_{ik}\mid\boldsymbol x_i)+
E(W_{ij}\mid\boldsymbol x_i)
E(W_{ik}\mid\boldsymbol x_i) =C_{ijk}+\nu_{ij}\nu_{ik}.
\end{align*}
These establish Equations~\eqref{eq:gmm_latent_mean}--\eqref{eq:gmm_latent_covariance}.

\section{Derivation of Conditional Moment Restrictions}
\label{app:conditional_moments}

By the common nonzero-core representation,
\[
\mathbf Z_i\mid(\mathbf x_i,R_i=1)
\overset{d}{=}
\mathbf W_i\mid(\mathbf x_i,\mathbf W_i\neq\mathbf0).
\]
Since $s_i=\Pr(\mathbf W_i\neq\mathbf0\mid\mathbf x_i)$, for any integrable function $g$ satisfying $g(\mathbf0)=0$,
\[
E[g(\mathbf Z_i)\mid\mathbf x_i,R_i=1]
=
\frac{E[g(\mathbf W_i)\mid\mathbf x_i]}{s_i}.
\]
Applying this identity to $g(\mathbf w)=w_j$, $w_j^2$ and $w_jw_k$, respectively, gives
\begin{align*}
E(Z_{ij}\mid\mathbf x_i,R_i=1)
&=\frac{\nu_{ij}}{s_i},\\
E(Z_{ij}^2\mid\mathbf x_i,R_i=1)
&=\frac{\nu_{ij}^2+V_{ij}}{s_i},\\
E(Z_{ij}Z_{ik}\mid\mathbf x_i,R_i=1)
&=\frac{\nu_{ij}\nu_{ik}+C_{ijk}}{s_i},
\qquad j<k.
\end{align*}

For the zero indicators, the preceding identity cannot be applied directly, since the indicators equal one at the all-zero vector. Instead, we derive their conditional probabilities using the definition of conditional probability.

For the marginal zero event, since
$\{\mathbf W_i=\mathbf0\}\subseteq\{W_{ij}=0\}$,
we have
\begin{eqnarray*}
\Pr(Z_{ij}=0\mid\mathbf x_i,R_i=1)&=&
\Pr(W_{ij}=0\mid\mathbf W_i\neq\mathbf0,\mathbf x_i)=
\frac{\Pr(W_{ij}=0,\mathbf W_i\neq\mathbf0\mid\mathbf x_i)}
{\Pr(\mathbf W_i\neq\mathbf0\mid\mathbf x_i)}\\
&=&
\frac{\Pr(W_{ij}=0\mid\mathbf x_i)
-\Pr(\mathbf W_i=\mathbf0\mid\mathbf x_i)}{s_i}=
\frac{q_{ij}-\pi_{0i}^{(W)}}{s_i}.
\end{eqnarray*}
Similarly, for $j<k$, the all-zero event is also contained in
$\{W_{ij}=W_{ik}=0\}$. Therefore,
\begin{eqnarray*}
\Pr(Z_{ij}=Z_{ik}=0\mid\mathbf x_i,R_i=1)
&=&
\Pr(W_{ij}=W_{ik}=0
\mid\mathbf W_i\neq\mathbf0,\mathbf x_i)\\
&=&
\frac{\Pr(W_{ij}=W_{ik}=0,
\mathbf W_i\neq\mathbf0\mid\mathbf x_i)}
{\Pr(\mathbf W_i\neq\mathbf0\mid\mathbf x_i)}\\
&=&
\frac{\Pr(W_{ij}=W_{ik}=0\mid\mathbf x_i)
-\Pr(\mathbf W_i=\mathbf0\mid\mathbf x_i)}{s_i}=\frac{q_{ijk}-\pi_{0i}^{(W)}}{s_i}.
\end{eqnarray*}

Subtracting these conditional expectations from the corresponding observed statistics yields the moment residuals in Equations~\eqref{eq:gmm_residual_first}--\eqref{eq:gmm_residual_pairwise_zero}, each satisfying
\[
E[\mathbf r_i(\boldsymbol\theta_0)
\mid\mathbf x_i,R_i=1]=\mathbf0.
\]

\section{Instrumented Moment Conditions and Integrability}
\label{app:instrumented_moments}

From the conditional moment restrictions established in Appendix~\ref{app:conditional_moments}, we have
\[
E[\mathbf r_i(\boldsymbol\theta_0)
\mid\mathbf x_i,R_i=1]=\mathbf0.
\]
For each covariate $x_{ih}$, $h=1,\ldots,q$, assuming the corresponding products are integrable, the law of iterated expectations gives
\begin{align*}
&E[x_{ih}\mathbf r_i(\boldsymbol\theta_0)
\mid R_i=1]\\
&\quad =
E\left[
E\left\{
x_{ih}\mathbf r_i(\boldsymbol\theta_0)
\mid\mathbf x_i,R_i=1
\right\}
\mid R_i=1
\right]\\
&\quad =
E\left[
x_{ih}
E\left\{
\mathbf r_i(\boldsymbol\theta_0)
\mid\mathbf x_i,R_i=1
\right\}
\mid R_i=1
\right]\\
&\quad =\mathbf 0.
\end{align*}
Stacking these restrictions across all $q$ covariates yields
\[
E[\mathbf g_i^+(\boldsymbol\theta_0)
\mid R_i=1]=\mathbf0,
\]
establishing Equation~\eqref{eq:gmm_population_moments}.

A sufficient integrability condition is
\[
E\left[
|x_{ih}|\,
\|\mathbf r_i(\boldsymbol\theta_0)\|
\mid R_i=1
\right]<\infty,
\qquad h=1,\ldots,q.
\]
This condition ensures that the instrumented moment expectations are well-defined. It is satisfied, for example, when the covariates are bounded and the conditional residuals have finite first absolute moments. Under the compound Poisson--Gamma specification with finite positive parameters, the claim statistics entering the first- and second-order moment restrictions have finite moments of the required orders.


\begin{thebibliography}{99}

\bibitem[Avanzi et~al.(2016)]{Avanzi2016}
Avanzi, B., Taylor, G., Vu, P. A., and Wong, B. (2016).
Stochastic loss reserving with dependence: A flexible multivariate Tweedie approach.
\textit{Insurance: Mathematics and Economics}, 71, 63--78.

\bibitem[Chamberlain(1987)]{Chamberlain1987}
Chamberlain, G. (1987).
Asymptotic efficiency in estimation with conditional moment restrictions.
\textit{Journal of Econometrics}, 34(3), 305--334.

\bibitem[Furman and Landsman(2010)]{Furman2010}
Furman, E. and Landsman, Z. (2010).
Multivariate Tweedie distributions and some related capital-at-risk analyses.
\textit{Insurance: Mathematics and Economics}, 46(2), 351--361.

\bibitem[Hansen(1982)]{Hansen1982}
Hansen, L. P. (1982).
Large sample properties of generalised method of moments estimators.
\textit{Econometrica}, 50(4), 1029--1054.

\bibitem[Hansen et~al.(1996)]{Hansen1996}
Hansen, L. P., Heaton, J., and Yaron, A. (1996).
Finite-sample properties of some alternative GMM estimators.
\textit{Journal of Business \& Economic Statistics}, 14(3), 262--280.

\bibitem[J{\o}rgensen and de Souza(1994)]{JorgensenDeSouza1994}
J{\o}rgensen, B. and de Souza, M. C. P. (1994).
Fitting Tweedie's compound Poisson model to insurance claims data.
\textit{Scandinavian Actuarial Journal}, 1994(1), 69--93.

\bibitem[J{\o}rgensen(1997)]{Jorgensen1997}
J{\o}rgensen, B. (1997).
\textit{The Theory of Dispersion Models}.
Chapman \& Hall, London.

\bibitem[Lambert(1992)]{Lambert1992}
Lambert, D. (1992).
Zero-inflated Poisson regression, with an application to defects in manufacturing.
\textit{Technometrics}, 34(1), 1--14.

\bibitem[Mullahy(1986)]{Mullahy1986}
Mullahy, J. (1986).
Specification and testing of some modified count data models.
\textit{Journal of Econometrics}, 33(3), 341--365.

\bibitem[Newey(1993)]{Newey1993}
Newey, W. K. (1993).
Efficient estimation of models with conditional moment restrictions.
In Maddala, G. S., Rao, C. R., and Vinod, H. D. (eds.),
\textit{Handbook of Statistics}, Vol. 11, pp. 419--453.
Elsevier.

\bibitem[So and Valdez(2025)]{SoValdez2025}
So, B. and Valdez, E. A. (2025).
Zero-inflated Tweedie boosted trees with CatBoost for insurance loss analytics.
\textit{Applied Soft Computing}, 177, 113226.

\bibitem[Tian et~al.(2018)]{Tian2018}
Tian, G.-L., Liu, Y., Tang, M.-L., and Jiang, X. (2018).
Type I multivariate zero-truncated/adjusted Poisson distributions with applications.
\textit{Journal of Computational and Applied Mathematics}, 344, 132--153.

\bibitem[Tweedie(1984)]{Tweedie1984}
Tweedie, M. C. K. (1984).
An index which distinguishes between some important exponential families.
In Ghosh, J. K. and Roy, J. (eds.),
\textit{Statistics: Applications and New Directions},
pp. 579--604.
Indian Statistical Institute, Calcutta.

\bibitem[Zhang et~al.(2020)]{Zhang2020}
Zhang, P., Calderin, E., Li, S., and Wu, X. (2020).
On the Type I multivariate zero-truncated hurdle model with applications in health insurance.
\textit{Insurance: Mathematics and Economics}, 90, 35--45.

\end{thebibliography}
\end{document}